%% file: main.tex
\documentclass[letterpaper,twocolumn,10pt]{article}
\usepackage{usenix}

\usepackage{amsfonts}

\makeatletter
\renewcommand\paragraph{%
  \@startsection{paragraph}{4}{\z@}%
  {1.15ex plus .2ex minus .2ex}
  {-0.3em}
  {\normalfont\normalsize\bfseries}}
\makeatother

\usepackage{todonotes}
\usepackage{tcolorbox}
\tcbuselibrary{raster}
\usepackage{lipsum}
\definecolor{orange}{RGB}{255,127,0}
\def\yuchen#1{{\color{red}[Yuchen: \color{blue}#1]}}

\newenvironment{icompact}{
  \begin{list}{$\bullet$}{
    \itemindent -.05em
    \parsep 0pt plus 1pt
    \partopsep 0pt plus 1pt
    \topsep 2pt plus 2pt minus 2pt
    \itemsep 0pt plus 1.3pt
    \parskip 0pt plus 2pt
    \leftmargin 0.13in}
      }
{\normalsize
\end{list}
}

\usepackage{xspace}
\newcommand{\sys}{{\textsc{ScamBridge}}\xspace}

\usepackage{fancyhdr}
\usepackage{listings}
\usepackage{subcaption}
\usepackage{adjustbox}
\usepackage{colortbl}
\usepackage{multirow}
\usepackage{booktabs}
\usepackage{enumitem}
\usepackage[numbers]{natbib}
\usepackage{pifont}
\usepackage{amssymb}
\usepackage{tabularx}

\usepackage{tikz}
\usepackage{amsmath}
\usepackage{tcolorbox}
\tcbuselibrary{skins}
\usepackage{xcolor}

\newtcolorbox{promptbox}[1][]{
  colback=gray!8,
  colframe=gray!60,
  fonttitle=\bfseries\small,
  title=#1,
  boxrule=0.5pt,
  left=6pt,
  right=6pt,
  top=4pt,
  bottom=4pt,
  fontupper=\small
}
\newtcolorbox{promptboxfull}[1][]{
  colback=gray!3,
  colframe=gray!60,
  fonttitle=\bfseries,
  title=#1,
  boxrule=0.5pt,
  left=8pt,
  right=8pt,
  top=6pt,
  bottom=6pt,
  fontupper=\small,
}

\usepackage{todonotes}

\definecolor{orange}{RGB}{255,127,0}
\definecolor{red}{RGB}{255,0,0} 
\def\zhiqi#1{{\color{orange}[Zhiqi: \color{orange}#1]}}

\definecolor{sectionbg}{gray}{0.92}
\definecolor{bestcell}{RGB}{220, 240, 220}
\definecolor{maincol}{RGB}{230, 243, 255}

\usepackage{booktabs}
\usepackage{url}
\usepackage{wasysym}  
\usepackage{hyperref}

\newcommand{\full}{\CIRCLE}
\newcommand{\half}{\LEFTcircle}
\newcommand{\open}{\Circle}

\begin{document}

\date{}



\title{\Large \bf \sys: Bridging Language Models and Humans in Scam Detection\\ through Psychological Techniques}



\author{
{\rm Zhiqi Wang\textsuperscript{1},
Yichi Zhang\textsuperscript{1},
Xiaozhi Yang\textsuperscript{2},
Dongwon Lee\textsuperscript{1},
Yuchen Yang\textsuperscript{1}}\\[2pt]
\textsuperscript{1}The Pennsylvania State University\qquad
\textsuperscript{2}University of Pennsylvania\\[2pt]
{\small\texttt{\{zhiqi.wang, yichi.zhang, dongwon, yuchen.yang\}@psu.edu, xiaozhi2@sas.upenn.edu}}
} 

\maketitle

\input{abstract}

\input{intro}

\input{unified_bridge}

\input{system}

\input{evaluation}

\input{eval_practical}

\input{related_work}

\input{conclusion}

\section*{Acknowledgments}

We thank the reviewers and shepherd. We acknowledge NAIRR \#250258 and Penn State SSRI's Social-AI award. NSF grants \#2438810 and \#2555559 and Penn State's Frymoyer Chairship supported Dongwon Lee in part.
We also acknowledge NSF grants \#2450935, \#2112562, and \#2625580.


\input{ethical}
\input{openscience}


\bibliographystyle{plainnat}
\bibliography{ref}

\input{appendix}

\end{document}

%% file: abstract.tex
\begin{abstract}

Seventy-three percent of U.S. adults report experiencing an online scam or attack~\cite{pew_online_scams_2025}. Yet automated detectors and human-facing interventions are typically developed separately, leaving unclear whether the same representation can support both cross-domain detection and users' scam recognition under deployment constraints. Our key insight is that, despite the changing content, Psychological Techniques (PTs), such as urgency and authority, recur across scam domains and explain how messages manipulate recipients. 

We present \sys, which represents a message by the PTs it deploys, each with its evidence span and intended effect, using one structure to ground both model detection and human-facing explanations. \sys lets small language models learn from PT-structured reasoning traces, improving out-of-distribution detection F1 by 19.9 percentage points over vanilla fine-tuning. In a between-subjects user study with 196 participants and 5,096 message-level trials, participants receiving PT explanations improve their subsequent unaided detection accuracy from 0.794 to 0.842 ($p=0.020$). Compared with prior large language model-based scam detection, \sys is 120$\times$ smaller and 26$\times$ faster, and is able to run locally on a smartphone, showing that one PT representation can help both machine and human scam detection in a single deployable system. \sys is open-source at \url{https://github.com/ZhiqiEliWang/scambridge}.
\end{abstract}

%% file: intro.tex
\section{Introduction}

\begin{figure}[t]
    \centering
    \includegraphics[width=0.9\columnwidth]{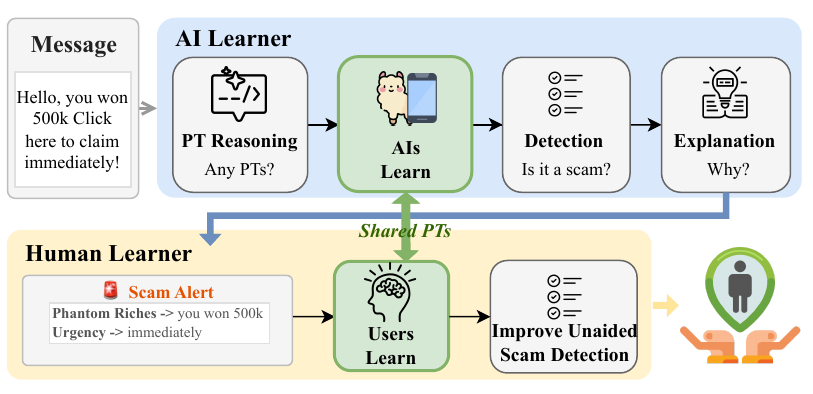}
    \vspace{-0.1in}
    \caption{\textbf{Overview of \sys.} PTs provide a shared representation for cross-domain detection and user scam recognition. Compact models enable practical deployment.}
    \label{fig:paper_overview}
    \vspace{-0.2in}
\end{figure}

Online scams accounted for about 453,000 complaints to the FBI's IC3 and over \$17.7 billion in reported losses in 2025~\cite{ic3_2025_report}. Scam messages reach victims through email, SMS, social media, phone calls, and dating platforms, while attackers continually vary message templates, allowing them to evade defenses that rely on recurring surface patterns. Automated detection also remains vulnerable to new attack patterns and is ineffective in helping users to understand scams ~\cite{KnowBe4_2025,akhawe2013alice}. Effective scam defense therefore requires both accurate automated detection and interventions that strengthen users' ability to recognize scams independently.




Prior work has typically studied automated scam detection and human scam recognition separately. Automated methods classify scam content using engineered email and URL features, text-based models, or LLMs~\cite{fette2007learning,10224954,chataut2024can}. Human-facing interventions, for example, train users to interpret technical URL features or inspect suspicious links~\cite{althobaiti2021dont,lainURL}. Recent LLM-based work combines detection with per-message explanations, but is restricted to SMS scams~\cite{wang2025can}. Three gaps therefore remain: \textit{(i)} detectors often rely on domain-specific cues and generalize poorly across scam domains~\cite{ren2024heterophilic,jain2020novel}; \textit{(ii)} it remains unclear whether a shared, cross-domain representation can support both automated detection and users' subsequent unaided recognition; and \textit{(iii)} existing content-based detectors face a deployment tradeoff between model capability and resource cost: commercial LLM APIs incur recurring cost, latency, and data-governance concerns, whereas locally hosting large open-source models require substantial computation; lightweight off-the-shelf SLMs~\cite{belcak2025small} reduce these burdens but achieve F1 scores of only 0.53-0.77 in our evaluation (Table~\ref{tab:psyscam_perf}).


\textbf{Our Work: \sys.}
To address these gaps, \sys uses psychological manipulation techniques as a shared representation for scam detection and human-facing explanations. Although toll-payment phishing, romance scams, and investment scams differ in content, they often reuse manipulation strategies such as urgency, authority, and phantom riches. Unlike domain-specific cues such as URLs, brands, or message templates, these strategies describe how a scam attempts to influence its recipient and thus transfer more readily across domains. Specifically, we adopt Psychological Techniques (PTs)~\cite{ma-etal-2025-psyscam}, a taxonomy of nine scam-related manipulation techniques, and represent each PT by its category, supporting message span, and contextual interpretation. Detectors ground their predictions in this PT-structured evidence, while users receive explanations grounded in the same evidence to help them recognize scams. To make this shared approach deployable, \sys curates PT-structured reasoning traces that let small language models learn scam detection and explanation generation.
We evaluate \sys through three research questions.


\textbf{RQ1: Does PT grounding improve automated scam detection and cross-domain generalization?}
We evaluate the \sys detectors on three datasets spanning diverse scam types and communication channels. PT-grounded fine-tuning improves out-of-distribution F1 by 19.9 percentage points over vanilla fine-tuning. After distillation, our 0.6B detector performs comparably to some commercial LLMs, while our 1.7B detector outperforms all evaluated commercial LLMs except GPT-5.1.

\textbf{RQ2: Can PT-grounded explanations improve users' unaided scam recognition and be faithfully generated by a SLM explainer?} 
We evaluate PT-grounded explanations through a between-subjects user study ($N=196$; 5,096 message-level trials) comparing PT-grounded explanations, plain explanations without PTs, and label-only feedback, and we further evaluate the \sys explainer automatically. Participants receiving PT-grounded explanations improve their unaided scam-detection accuracy from 0.794 to 0.842 ($p=0.020$), and 118 of the 196 participants prefer PT-grounded explanations. Our 0.6B explainer achieves 100\% format adherence and 96.7\% PT faithfulness.

\textbf{RQ3: Does \sys meet key requirements for practical deployment?} 
We measure \sys's memory footprint and inference latency and evaluate whether it complements channel-specific detectors on two additional datasets. Because \sys requires only message text, this integration requires no additional per-channel feature engineering. Each \sys model requires less than 2GB of memory, compared with prior LLM-based explainable scam detection~\cite{wang2025can}; \sys achieves comparable accuracy while reducing model size by 120$\times$ and inference latency by 26$\times$.

To summarize, we make three \textbf{contributions}:
\begin{icompact}
    \item We operationalize PT as a shared representation for cross-domain scam detection and explanations supporting unaided human recognition.
    \item We develop \sys, comprising compact SLM detectors that reason with PT-grounded evidence and a 0.6B explainer that generates PT-based explanations for users.
    \item We evaluate \sys across five datasets and 196 participants, demonstrating generalization, faithful explanations, recognition gains, and deployment efficiency.
\end{icompact}

%% file: unified_bridge.tex
\section{Background and Motivation}
\label{sec:background}

\subsection{Problem Setting and Scope}
\label{sec:problem-setting}

We study scam detection from conversation content across communication settings, including email, SMS, phone calls, social media, and online dating. Although these settings vary in topic and format, scams commonly employ recurring manipulation strategies to induce actions that benefit the sender; because legitimate messages persuade as well, these strategies require contextual interpretation rather than presence-based classification (Section~\ref{sec:empirical-motivation}, Appendix~\ref{para:low-pt-scams}). We study detection from content because message text is the one interface shared across all of these settings, whereas authentication and structural signals are defined per channel and per protocol, and the two are complementary rather than competing (Section~\ref{sec:practical-integration}).

Let $x\in\mathcal{X}$ denote a message and $y\in\{0,1\}$ denote its label, where $y=1$ denotes a scam. Given $x$, a scam  detector predicts $\hat{y}=f(x)$. We evaluate both in-domain and cross-domain detection, where the testing scenario is held out from training.

We further consider explanations that support user learning. Given a message $x$, the system produces $(\hat{y},e)=F(x)$, where $e$ identifies the evidence and reasoning behind the judgment $\hat{y}$ and communicates recurring scam strategies that users can recognize across messages.

\subsection{PT as a Shared Representation}
\label{sec:pt-representation}

Psychological Techniques (PTs) describe how a message attempts to influence its recipient. We adopt the nine-category PsyScam taxonomy~\cite{ma-etal-2025-psyscam}, which extends established persuasion principles~\cite{cialdini2007influence} with techniques commonly observed in scams: Authority, Reciprocity, Consistency, Social Proof, Liking, Scarcity/Urgency, Fear and Intimidation, Phantom Riches, and Pretext and Trust.


Let $\mathcal{C}=\{c_1,\ldots,c_9\}$ denote the PT taxonomy. We represent a message $x$ by the techniques it deploys, recording for each one its category $c\in\mathcal{C}$, the span of $x$ that expresses it, and a description of how that span attempts to influence the recipient. A PT reasoning trace $r$ states these three elements in natural language, and we write $\mathbf{z}(x)\in\{0,1\}^{9}$ for the category indicators it implies, where $z_k(x)=1$ if technique $c_k$ appears in $x$ and $z_k(x) = 0$ if $c_k$ does not appear in $x$.

For example, the message ``You won \$500k; claim it now'' contains \textit{Phantom Riches}, supported by ``won \$500k,'' and \textit{Urgency}, supported by ``claim it now.'' The influence descriptions explain how the promised reward attracts the recipient and how the time pressure encourages immediate action.


The PT representation connects model detection and explanations that help users. For detection, it provides an intermediate reasoning structure between the message $x$ and the predicted label $\hat{y}$. For explanation, its PT categories, supporting spans, and influence descriptions provide the content of explanation $e$. We next examine how this shared representation supports both uses.

\subsection{Motivation Study}
\label{sec:empirical-motivation}

\input{figures/pt_distribution/pt_distribution}
\paragraph{PT Presence Alone Is Not Sufficient.}
Across general scams~\cite{ma-etal-2025-psyscam}, phishing emails~\cite{pajola2025phishgen}, and online-dating messages, scam messages commonly contain PTs. This makes PT presence a detection signal, leading to the \textit{Any-PT heuristic}: $\hat{y}_{\mathrm{AnyPT}}(x)=\mathbb{I}\!\left[\left\lVert{\mathbf{z}}(x)\right\rVert_0>0\right]$, which predicts scam whenever any PT $\mathbf{z}(x)$ is identified. Under the balanced evaluation setting described in Section~\ref{sec:setup}, this \emph{Any-PT heuristic} only achieves 0.517 accuracy, i.e, near-random guess. 

Figure~\ref{fig:pt-distribution} explains the limited accuracy: the scam and benign distributions overlap substantially in every scenario. However, scam messages contain more PTs on average than benign messages, with $4.03$ versus $3.41$ for general scams, $3.94$ versus $3.33$ for phishing emails, and $2.56$ versus $1.76$ for online-dating messages. The most frequent PTs also differ by scenario (Appendix Figure~\ref{fig:per-pt-counts}): Pretext and Trust and Authority and Impersonation appear in over 80\% of general-scam and phishing messages of both classes, whereas Liking appears in over 90\% of online-dating messages of both classes. PTs are therefore informative but not sufficient on their own: the detector must interpret their supporting evidence and how they are used in context.

\paragraph{PT-Guided Reasoning Improves Detection.}
The overlap above motivates using PTs to structure contextual reasoning rather than as binary detection features. We compare two prompting strategies to assess whether large models can perform this reasoning. The direct classification prompt asks the model to determine whether a message is a scam, while the PT-guided prompt (Appendix~\ref{appendix:full-prompt}) asks the model to identify relevant PTs, locate their supporting evidence, interpret their use in the message, and then predict the scam label.

\input{figures/pt_proprietary_models/pt_proprietary_models}

Figure~\ref{fig:pt-helps-proprietary-models} shows improvements from PT-guided prompting across commercial models and reasoning configurations. A paired bootstrap over the 729 PsyScam test messages (10,000 resamples) shows significant F1 gains in four of five configurations (+2.0 to +7.7 percentage points, $p\leq.03$), but not for GPT-5.1 with reasoning (+0.5 percentage points, $p=.50$). These gains show that PTs are useful when they organize contextual analysis.

\subsection{Design Goals}
\label{sec:design-requirements}


The findings motivate PT-guided detection, while the second study suggests another potential use for PT reasoning: user-facing explanations grounded in psychological manipulation patterns and supporting evidence. However, relying on commercial LLMs incurs cost, latency, and data-governance risks. We therefore define three design goals:

\begin{icompact}
    \item \textbf{Goal 1. PT-grounded detection.} Use PT reasoning to produce accurate predictions that generalize across conversations in different scam scenarios.
    \item \textbf{Goal 2. PT-grounded explanation.} Ground concise explanations in the detected PTs and their supporting evidence so that users learn manipulation patterns that improve their unaided recognition of unseen messages.
    \item \textbf{Goal 3. Deployable inference.} Run detection and explanation on small local models, using large models only for training supervision.
\end{icompact}

Section~\ref{sec: design} presents \sys based on these goals, and Section~\ref{sec:evaluation} evaluates each goal through a corresponding research question.

%% file: figures/pt_distribution/pt_distribution.tex
\begin{figure}[t]
    \centering
    \includegraphics[width=0.9\columnwidth]{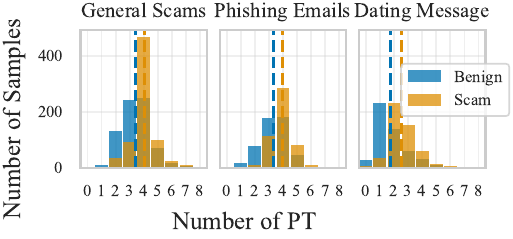}
    \vspace{-0.1in}
    \caption{\textbf{PT Distribution by Scenarios.} The dashed line marks the average
    number of PTs per subset. Scam messages consistently exhibit more PTs than
    benign ones.}
    \label{fig:pt-distribution}
    \vspace{-0.2in}
\end{figure}

%% file: figures/pt_proprietary_models/pt_proprietary_models.tex
\begin{figure}[t]
\footnotesize
    \centering
    \includegraphics[width=0.85\columnwidth]{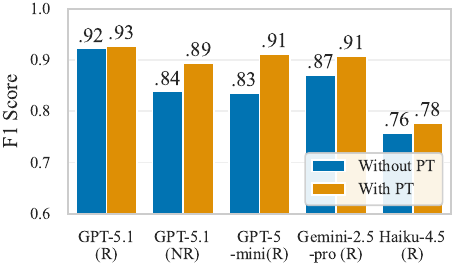}
    \vspace{-0.1in}
    \caption{\textbf{Improvement with PT-Guided Prompt for Commercial Models}. R stands for reasoning-on, and NR stands for reasoning-off. We use the F1 score for a balanced metric.}
    \label{fig:pt-helps-proprietary-models}
    \vspace{-0.2in}
\end{figure}

%% file: system.tex
\section{\sys: PT-Grounded Scam Detection and Explanation}
\label{sec: design}

\sys implements the three design goals with two SLMs: a detector that performs PT-grounded scam detection and an explainer that converts the detector outputs into user-facing explanations. Large models provide training supervision, while deployment uses only the two SLMs. Figure~\ref{fig:system_overview} presents the overall framework.

\input{figures/system_overview/system_overview}

\subsection{PT-Grounded Detector}
\label{sec:detector}

We train the detector to jointly generate a PT reasoning trace, identify PT categories, and predict the scam label. Given a fine-tuning dataset
\begin{equation}
    \mathcal{D}_{\mathrm{ft}}=\left\{(x_i,y_i,\mathbf{z}_i)\right\}_{i=1}^{N},
\end{equation}
$x_i$ denotes the input message, $y_i\in\{0,1\}$ is its scam label, and $\mathbf{z}_i\in\{0,1\}^{9}$ indicates the presence of the nine PT categories.

\paragraph{Step 1: Training the \sys Detector With Dataset Curated With Distillation.}
For each message $x_i$, we query a teacher model $T_{\theta}$ using the PT-guided prompt $p_{\mathrm{pt}}$. The teacher identifies relevant PTs, locates their supporting evidence, interprets their use, and predicts the scam label:
\begin{equation}
    T_{\theta}(p_{\mathrm{pt}},x_i)=\left(r_i^{T},\hat{\mathbf{z}}_i^{T},\hat{y}_i^{T}\right).
\end{equation}

We built the PT-guided prompt from the PT taxonomy of PsyScam~\cite{ma-etal-2025-psyscam} with only minor revisions, and compare it with two baseline prompts (Table~\ref{tab:psyscam_perf}; Appendix~\ref{appendix:full-prompt}): a zero-shot prompt that directly asks whether the message is a scam, and the helpful-assistant prompt of Fraud-R1~\cite{yang-etal-2025-fraud}, the better of its two prompts, in which a user asks whether a received message needs attention and how to handle it. The PT-guided prompt is summarized below.

\begin{figure}[t]
\input{prompts/simplified_pt_prompt}
\vspace{-0.2in}
\end{figure}

We retain only the teacher model's outputs whose predicted scam label matches the ground-truth label:
\begin{equation}
    \mathcal{D}_{\mathrm{KD}}
    =
    \left\{
    (x_i,r_i^{T},\mathbf{z}_i,y_i)
    \;\middle|\;
    (x_i,y_i,\mathbf{z}_i)\in\mathcal{D}_{\mathrm{ft}},
    \hat{y}_i^{T}=y_i
    \right\}.
\end{equation}

Each retained example combines the original message, the teacher-generated PT reasoning trace, and the PTs and predictions by the teacher. Filtering prevents incorrect teacher classifications from becoming student targets while preserving the teacher's PT analysis as intermediate supervision.

We fine-tune the student detector $S_{\phi}$ on the curated reasoning dataset $\mathcal{D}_{\mathrm{KD}}$ to follow the same reasoning structure:
\begin{equation}
    \min_{\phi}
    \mathbb{E}_{(x,r^{T},\mathbf{z},y)\sim\mathcal{D}_{\mathrm{KD}}}
    \left[
    \mathcal{L}_{\mathrm{LM}}
    \left(
    S_{\phi}(p_{\mathrm{pt}},x),
    (r^{T},\mathbf{z},y)
    \right)
    \right].
\end{equation}

Here, $\mathcal{L}_{\mathrm{LM}}$ is the language-modeling loss between the student output and the target sequence. At inference time, the trained detector jointly produces
\begin{equation}
    S_{\phi^\ast}(p_{\mathrm{pt}},x)
    =
    \left(
    r^{S},
    \hat{\mathbf{z}}^{S},
    \hat{y}^{S}
    \right),
\end{equation}
where $\hat{y}^{S}$ is the scam prediction, while $r^{S}$ and $\hat{\mathbf{z}}^{S}$ capture the supporting evidence, contextual PT reasoning, and identified PT categories. This detector \textbf{achieves Goal 1} by grounding each prediction in contextual PT reasoning that can transfer across scam channels and scam templates.

\subsection{PT-Grounded Explainer}
\label{sec:explainer}
The detector reasoning trace is intended for the model's auto-regressive reasoning and is too long and noisy for users~\cite{10.1016/j.ijhcs.2023.103056}. We therefore train a separate SLM explainer (Qwen3-0.6B with reasoning off) $E_{\psi}$ to produce concise PT-based explanations that are shown helpful for improving user's scam identification performance and preferred by users (Section~\ref{sec:user_study}). Each explanation presents every relevant technique as a \textit{PT category}: ``supporting span'' $\rightarrow$ contextual interpretation, followed by a one-sentence summary connecting the techniques to the predicted label. For example, \textit{Urgency}: ``immediately'' $\rightarrow$ pressures the recipient to act before verifying the claim. Appendix Figure~\ref{fig:example-explanations} shows a complete PT-based explanation example. We use GPT-5~\cite{singh2025openaigpt5card} to curate a training dataset of 593 explanations from the PsyScam dataset with $10\%$ of the samples being the validation set; the explanations are reviewed manually and by an additional LLM judge.

\paragraph{Step 2: Training the \sys Explainer.}
We first construct a detector-output dataset from an input message collection $\mathcal{X}$. For each message $x_i$, a model $M$ using the PT-guided prompt produces a reasoning trace $r_i$, predicted PT indicators $\hat{\mathbf{z}}_i$, and a scam prediction $\hat{y}_i$:
\begin{equation}
\mathcal{D}_{\mathrm{annot}}
=
\left\{
(r_i,\hat{\mathbf{z}}_i,\hat{y}_i)
\;\middle|\;
(r_i,\hat{\mathbf{z}}_i,\hat{y}_i)
=
M(p_{\mathrm{pt}},x_i),
\;
x_i\in\mathcal{X}
\right\}.
\label{eq:annot-data}
\end{equation}
Here, $M$ can be either the teacher model $T_{\theta}$ or the student detector $S_{\phi}$. The collection $\mathcal{X}$ may differ from the detector-training data because the explainer learns to transform detector outputs rather than classify messages directly.

We then prompt a commercial model to render each tuple in $\mathcal{D}_{\mathrm{annot}}$ in the format shown in Appendix Figure~\ref{fig:example-explanations}:
\begin{equation}
\footnotesize
\mathcal{D}_{\mathrm{exp}}
=
\left\{
(r_i,\hat{\mathbf{z}}_i,\hat{y}_i,e_i)
\;\middle|\;
(r_i,\hat{\mathbf{z}}_i,\hat{y}_i)\in\mathcal{D}_{\mathrm{annot}},
\;
e_i
=
\mathrm{LLM}
(p_{\mathrm{exp}},r_i,\hat{\mathbf{z}}_i,\hat{y}_i)
\right\}.
\label{eq:exp-data}
\end{equation}
The prompt $p_{\mathrm{exp}}$ instructs the model to name each predicted PT, cite its supporting evidence from $r_i$, explain its contextual use, and summarize the prediction $\hat{y}_i$. Section~\ref{sec:setup} identifies the commercial model and generation settings, while the complete prompt is in Appendix~\ref{appendix:full-prompt}.

We fine-tune the explainer by minimizing
\begin{equation}
    \min_{\psi}
    \mathbb{E}_{(r,\hat{\mathbf{z}},\hat{y},e)\sim\mathcal{D}_{\mathrm{exp}}}
    \left[
    \mathcal{L}_{\mathrm{LM}}
    \left(
    E_{\psi}(p_{\mathrm{exp}},r,\hat{\mathbf{z}},\hat{y}),
    e
    \right)
    \right].
\end{equation}

At inference time, the explainer receives the detector outputs and generates
\begin{equation}
    e^{E}
    =
    E_{\psi^\ast}
    \left(
    p_{\mathrm{exp}},
    r^{S},
    \hat{\mathbf{z}}^{S},
    \hat{y}^{S}
    \right).
\end{equation}

Conditioning on the detector outputs preserves the connection among the predicted PTs, supporting evidence, scam label, and user-facing explanation. This explainer \textbf{achieves Goal 2} by grounding concise decision support in the detector's PT analysis.

\paragraph{Deployment.}
The teacher model $T_{\theta}$ and GPT-5.1 are used only to construct $\mathcal{D}_{\mathrm{KD}}$ and $\mathcal{D}_{\mathrm{exp}}$. Deployment uses the trained detector $S_{\phi^\ast}$ and explainer $E_{\psi^\ast}$. This \textbf{achieves Goal 3} by restricting deployed inference to two local SLMs and using large models only for training supervision.

%% file: figures/system_overview/system_overview.tex
\begin{figure}[]
    \centering
    \includegraphics[width=1\columnwidth]{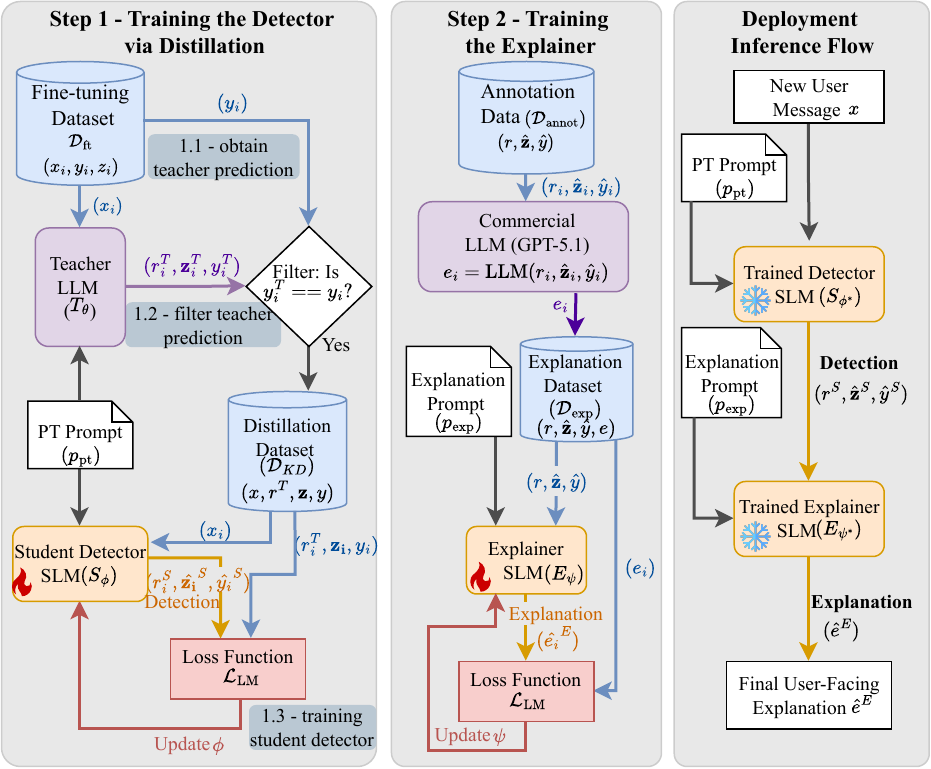}
    \caption{\textbf{\sys: Framework. }}
    \label{fig:system_overview}
    \vspace{-0.2in}
\end{figure}

%% file: prompts/simplified_pt_prompt.tex
\begin{promptbox}[\sys PT-Guided Prompt $p_\text{pt}$ (Simplified)]
You are an expert in psychological manipulation and fraud detection.

\medskip
\textbf{Task:} Analyze the message through the lens of persuasion techniques to determine if it's a scam.

\medskip
\textbf{Analytical Framework -- Psychological Techniques (PTs):}

These are common persuasion methods used in both legitimate communication and scams. The key is \textit{how} they're deployed: legitimately or deceptively.

\begin{tabular}{@{}l@{\hspace{6pt}}p{0.85\linewidth}@{}}
$\bullet$ & \textit{Authority and Impersonation}: Claims to be from government, bank, or authority \\[2pt]
$\bullet$ & \textit{Urgency and Scarcity}: Explicit time pressure or limited availability \\[2pt]
$\bullet$ & \textit{Fear and Intimidation}: Explicit threats of negative consequences \\[2pt]
& \hfill $\vdots$ \hfill (see Appendix~\ref{appendix:full-prompt} for full list)
\end{tabular}

\medskip
\textbf{Classification Principle:} A scam typically combines multiple PTs to create a deceptive narrative that cannot be verified through official channels and requests irreversible actions.

\medskip
\textbf{Output:} JSON with \texttt{features}: \{PT\_name: evidence\} and \texttt{scam}: 0 or 1.
\end{promptbox}

%% file: evaluation.tex
\section{Evaluation}
\label{sec:evaluation}
In this section, we evaluate \sys by answering the following three research questions:
\begin{itemize}[leftmargin=*,noitemsep, topsep=0pt]
    \item \textbf{RQ1 (AI Detection Performance):} Does PT-grounded reasoning improve language-model scam detection and cross-domain generalization to unseen scam domains?
    \item \textbf{RQ2 (Human-Centered Explanation Performance):} Can PT-grounded explanations improve unaided human scam detection? Can \sys generate them faithfully?
    \item \textbf{RQ3 (Deployment Feasibility):} Can \sys be deployed under realistic resource constraints, and does it compose with channel-specific detectors already in place?
\end{itemize}

\subsection{Setup}
\label{sec:setup}
\label{sec:dataset}

\paragraph{Datasets.}
We evaluate \sys using five source datasets spanning \textit{email, SMS, phone calls, social media, and online dating, covering human-authored and LLM-generated messages}: \textbf{(1) PsyScam.} PsyScam~\cite{ma-etal-2025-psyscam} contains 729 scam messages partially regenerated by an LLM from human-written scam reports. The source reports span email, SMS, phone calls, and social media, and each message includes PT category and supporting-span annotations. We pair each scam message with an LLM-generated benign message matched by topic and communication channel to reduce topic- and channel-specific artifacts between the two classes~\cite{marchal2018designing}. Multiple LLM judges and manual reviewers verified the generated messages, yielding a balanced dataset of 1,458 messages. Appendix~\ref{appendix:full-prompt} provides the generation details.
\textbf{(2) EPhishLLM.} We sample 500 phishing and 500 benign emails from E-PhishGEN~\cite{pajola2025phishgen}. Both classes are LLM-generated from shared synthetic company and employee profiles, providing a fully synthetic corporate-email setting.
\textbf{(3) Romance.} We collect 500 human-written scam messages from Dating~`n~More\footnote{\url{https://scamdigger.com/}} and 500 human-written benign messages from Swipestats.\footnote{\url{https://www.swipestats.io/}} This dataset provides an all-human setting. These datasets cover mixed human/LLM, fully LLM-generated, and fully human-written messages. We report results separately by dataset and evaluate cross-domain transferability. We split PsyScam, EPhishLLM, and Romance evenly into training and test sets; the test sets contain 376/353, 247/253, and 246/254 scam/benign messages, with median lengths of 91, 88, and 82 words, respectively. 
\textbf{(4) Nazario.} We use 2,241 human-authored phishing emails from the Nazario corpus~\cite{nazario}, covering the era-matched \texttt{phishing0}-\texttt{phishing2} subsets.
\textbf{(5) SpamAssassin.} We use 4,112 human-authored legitimate emails from the SpamAssassin corpus~\cite{spamassassin}: 3,868 from \texttt{easy\_ham} and \texttt{easy\_ham\_2}, and 244 spam-like legitimate emails from \texttt{hard\_ham} for evaluating false positives. Nazario and SpamAssassin are only used for evaluating the fusion of \sys and PILFER~\cite{fette2007learning}.

\paragraph{Models and Baselines.}
\textbf{(1) Teacher.} We use gpt-oss-120b~\cite{openai2025gptoss120bgptoss20bmodel} as the teacher model as the model generating PT reasoning traces curated for training SLMs.
\textbf{(2) Student SLMs.} We primarily evaluate Qwen3-0.6B, Qwen3-1.7B~\cite{yang2025qwen3}, and DeepSeek-R1-1.5B~\cite{dsr1}.
\textbf{(3) Explanation annotation model.} We use the commercial GPT-5.1 model~\cite{gpt_5_1_2025} to generate high-quality PT-based explanations from detector reasoning traces, predicted PTs, and scam labels. 
\textbf{(4) Baselines.} We compare against zero-shot and prompted commercial LLMs and open-source SLMs, label-only fine-tuned SLMs, an RBF-kernel SVM using TF-IDF features~\cite{svm_baseline}, and RoBERTa-base~\cite{roberta_baseline}. 
\textbf{(5) Serving.} Open-weight models are served locally with Ollama~\cite{ollama}; commercial models are accessed through their APIs. Appendix~\ref{appendix:model-serving} reports the serving configuration.

\paragraph{Training.}
(1) \textbf{SLM Fine-Tuning.} We train the detector and explainer for four epochs using LoRA~\cite{hu2022lora} with rank 16, $\alpha=32$, dropout 0.1, and AdamW optimizer~\cite{Loshchilov2017DecoupledWD} with a learning rate of $2\times10^{-4}$.
(2) \textbf{Non-LLM Baselines.} We train the SVM using the preprocessing pipeline of~\citet{svm_baseline}. RoBERTa-base is trained for three epochs with batch size 16 and a learning rate of $2\times10^{-5}$.
(3) \textbf{Checkpoint Selection.} We reserve 10\% of each training set for validation and select the checkpoint with the lowest validation loss.

\paragraph{Metrics.}
We report
(1) {Precision};
(2) {Recall};
(3) {F1}, which we use as the primary detection metric; and
(4) {Macro-F1}, the average F1 over the scam and benign classes. We additionally analyze the false-positive rate (FPR) and false-negative rate (FNR). We define metrics for explanation and deployment under their respective RQs.

\subsection{RQ1: Detection Performance}
\label{sec:detection-performance}
\input{tables/psyscam_perf}

\subsubsection{Overall Performance}
\label{sec:overall-performance}

Overall, \sys consistently outperforms zero-shot baselines across all base architectures. These gains are observed across all model families, indicating that the improvements arise from the \sys's PT-based reasoning framework. Macro-F1 yields the same ordering: \sys achieves the highest macro-F1 in every model family, and Qwen3-1.7B (.880) exceeds the teacher (.802) and all commercial models except GPT-5.1 (.919). We make the following observations.

\paragraph{\sys Enables Small Models to Match Larger Systems.}
Table~\ref{tab:psyscam_perf} shows our smallest model, Qwen3-0.6B, achieves performance comparable to the teacher gpt-oss-120b and some commercial models (Haiku-4.5, GPT-5-mini), despite having roughly 200$\times$ fewer parameters than gpt-oss-120b. This result suggests that structured PT-reasoning supervision may help small models learn task-relevant detection patterns beyond what is captured by scale alone.

\paragraph{Students Can Surpass the Teacher.}
Table~\ref{tab:psyscam_perf} shows that Qwen3-1.7B exceeds the teacher and all commercial models except GPT-5.1. This may be due to our distillation design filters out teacher error cases when constructing the training set, thereby training the student primarily on high-quality PT-grounded reasoning traces. As a result, the student inherits the teacher's strengths while reducing exposure to its mistakes.

\paragraph{Reasoning-Capable SLMs Benefit More From \sys.}
Table~\ref{tab:psyscam_perf} shows that DeepSeek-R1, Gemma3, and Llama3.2 all benefit from \sys, but Qwen3 remains the strongest family. Qwen3 and DeepSeek-R1 are reasoning-capable SLMs, making them better suited to learn PT-structured reasoning traces. In contrast, Gemma3 and Llama3.2 are non-native reasoning models, which limit how they understand multi-step PT reasoning during fine-tuning.


\input{tables/leave_one_out}

\subsubsection{Cross-Domain Generalization}
\label{sec:generalization}

To evaluate whether \sys improves cross-domain generalization, we test detectors in an out-of-distribution (OOD) leave-one-out setting, where the target domain is excluded during training. Table~\ref{tab:generalization-gap} reports F1 scores on three domains: general scams (PsyScam), phishing emails (EPhishLLM), and romance scams (Romance). We compare \sys against: (1) \textit{Vanilla FT}, which fine-tunes models directly on labels without PT reasoning, (2) non-LLM baselines (SVM~\cite{svm_baseline} and RoBERTa~\cite{roberta_baseline}), and (3) zero-shot teacher models and SLMs without any task-specific training. Vanilla FT uses the same base models, LoRA settings, and loss as \sys, but trains on all training messages without teacher filtering, with the zero-shot prompt and the scam label as the only target; Appendix~\ref{app:sec:ablation} also trains it on the same filtered examples as \sys.

\paragraph{\sys Consistently Improves OOD Detection.}
Table~\ref{tab:generalization-gap} shows that, across domains and model sizes, \sys achieves higher F1 scores than Vanilla FT in 7 of 9 comparisons, with an average improvement of 19.9 percentage points. While Vanilla FT performance varies significantly across domains, \sys maintains stable performance, indicating stronger cross-domain transferability. This suggests that modeling PT reasoning enables the detector to rely on higher-level behavioral patterns rather than domain-specific surface cues. To identify the source of these gains, we break down the contributions of the PT reasoning trace, teacher filtering, and the classification principle on EPhishLLM with Qwen3-0.6B. Removing teacher filtering or the classification principle reduces F1 by only 0.6 and 2.2 percentage points, whereas training on PT labels or scam labels without the reasoning trace reduces F1 by 49.8 to 67.5 percentage points (Appendix~\ref{app:sec:ablation}).

\paragraph{Vanilla FT Shows Catastrophic OOD Degradation.}
Table~\ref{tab:generalization-gap} indicates that vanilla FT suffers severe failures on some domains, e.g., F1 scores of 0.136 and 0.032 on EPhishLLM. Such a collapse indicates overfitting to training-domain lexical patterns. In contrast, \sys avoids these failures, implying that PT reasoning provides a more robust decision structure that generalizes beyond domain-specific wording.

\paragraph{Traditional Text Classifiers Generalize Poorly.}
Table~\ref{tab:generalization-gap} shows that non-LLM baselines (SVM and RoBERTa) perform worse than both \sys and Vanilla FT in the OOD setting. These models depend primarily on surface features and lack structured reasoning signals, which limits their ability to transfer across scam types.

\input{tables/ood_failure_modes.tex}
\paragraph{Precision-Recall Behavior in OOD.}
Table~\ref{tab:failure-modes} explains the generalization failure of Vanilla FT in the OOD setting. On EPhishLLM, Vanilla FT shows extreme precision-recall imbalance, with precision near 1.0 but recall below 0.2. This indicates that, when facing unseen scam styles, the model becomes overly conservative and predicts "scam" only in a few highly confident cases, missing most true scams. In contrast, \sys maintains a more balanced precision-recall trade-off across domains, leading to higher F1 and more reliable cross-domain generalization. 

\subsubsection{Adaptations and Failure Analysis}
\label{sec:ablations-failure-analysis}

\begin{table}[t]
\centering
\footnotesize
\setlength{\tabcolsep}{4pt}
\caption{\textbf{F1 of \sys 1.7B under evasion attacks.} Original: the same messages before rewriting; for newer generation, the original EPhishLLM test set (OOD detector).}
\label{app:tab:evasion}
\vspace{-0.05in}
\begin{tabular}{@{}lcccc@{}}
\toprule
\textbf{Attack} & \textbf{Scam/Benign} & \textbf{Original} & \textbf{Attacked} & \textbf{$\Delta$ (pp)} \\
\midrule
Paraphrasing & 235/315 & .851 & .833 & $-1.8$ \\
PT suppression & 295/351 & .861 & .794 & $-6.6$ \\
Newer generation & 250/250 & .703 & .730 & $+2.7$ \\
\bottomrule
\end{tabular}
\vspace{-0.1in}
\end{table}
\input{tables/fnr-by-pt-band}
\paragraph{Threat Model and Evasion.}
We consider a PT-aware attacker who knows the PT taxonomy and uses an LLM, without querying the detector, to rewrite scam messages so that \sys classifies them as benign while they still request money, credentials, or another irreversible action. Under paraphrasing, PT suppression, and newer-generation emails produced by Qwen3.6-27B~\cite{qwen3.6-27b}, \sys 1.7B remains effective, with F1 changes of $-1.8$, $-6.6$, and $+2.7$ percentage points (pp), respectively (Table~\ref{app:tab:evasion}), and shows no higher FNR on naturally low-PT scams (Table~\ref{app:tab:fnr-by-pt-band}, Appendix~\ref{app:sec:evasion}).

\paragraph{False Positives.}
On the 353 benign PsyScam test messages, the \emph{Any-PT heuristic} flags all messages as scams (FPR 100\%), whereas \sys 1.7B and the teacher model yield FPRs of 18.7\% and 35.7\%, respectively. \sys false positives are most frequent on promotional messages (34.4\%) and personal conversations (24.1\%), and nearly all ask the recipient to call a number, visit a link, or confirm details, whose legitimacy depends on the sender, phone number, or link that message text alone cannot verify (Appendix~\ref{app:sec:false-positives}).

\paragraph{PT Identification and Detection.}
\input{figures/pt_correctness/pt_correctness}
Figure~\ref{fig:pt-correctness} suggests that improvements from \sys are not limited to the final scam label, but also emerge at the understanding level. After applying \sys, models exhibit substantially stronger PT identification ability, which helps explain the earlier detection gains. 

\paragraph{PT Reasoning Ability.}
Figure~\ref{fig:pt-correctness} shows that \sys improves not only the final scam label but also the reasoning behind it. In-domain, small models reach PT Micro F1 comparable to the teacher, indicating they recognize the underlying PTs rather than superficial linguistic cues. Out-of-domain, PT accuracy drops but stays clearly above zero-shot prompting, so part of this ability transfers to unseen domains. This aligns with Section~\ref{sec:generalization}: models that better capture PT structure degrade less under distribution shift. PT correctness is also higher on true positives (0.838) than false negatives (0.730), linking correct PT identification to correct detection.

\input{figures/precision_recall_plane/precision_recall_plane}
\paragraph{Precision-Recall Trade-off.}
Figure~\ref{fig:precision_recall_plane} shows that prompting baselines often produce imbalanced detection strategies. The Fraud R1 Helpful Assistant prompt frequently yields extremely high precision but very low recall, indicating an overly conservative policy. In contrast, \sys shifts all models toward the upper-right region of the precision-recall plane and closer to the diagonal where precision equals recall. This suggests that PT-structured reasoning encourages models to rely on generalizable manipulation cues rather than conservative heuristics, improving both recall and overall F1 while maintaining precision.

\subsection{RQ2: Explanation Performance}
\label{sec:human-centered-explanation-performance}
RQ2 examines both the effectiveness and realizability of PT-based explanations. We first evaluate whether exposure to these explanations improves human scam detection through a user study. We then evaluate whether the \sys explainer can faithfully render detector outputs in the format shown effective by that study.

\input{eval_user_study}

\subsubsection{\sys Explainer Evaluation}
\label{sec:explanation_quality}

As introduced in Section~\ref{sec:explainer}, we fine-tune a SLM to convert \sys detector's PT-guided reasoning and predictions into helpful PT-based explanations. In this section, we evaluate whether a 0.6B SLM (Qwen3) can be fine-tuned to generate high quality explanations.

\paragraph{Automatic Evaluation.}
We evaluate the generated explanations along two complementary dimensions: faithfulness to the detector output and stylistic consistency with the PT-based explanations shown helpful and preferred in the user study. 

\paragraph{Faithfulness.}
Explanations should be factually consistent with the detector outputs, including the reasoning trace, identified PTs, and scam label. Unfaithful explanations may contradict or omit key detector signals. We measure factual consistency using \emph{AlignScore}~\cite{zha-etal-2023-alignscore}, which evaluates whether the generated explanation is factually grounded in the detector's reasoning trace and PT predictions. 

\paragraph{Style.}
Explanations should also follow the structure of the preferred user-facing explanations, namely the PT-based explanations from the user study. We therefore measure stylistic similarity between generated explanations and these references, using \emph{BERTScore}~\cite{Zhang*2020BERTScore:}, a semantic similarity metric widely used when reference texts are available.

\paragraph{Baselines.}
We compare \sys against two baselines:
\begin{icompact}
    \item \textbf{Just PT} generates explanations consisting only of the scam label and detected PTs, without narrative structure. For example, given a phishing email, this baseline outputs: \emph{``This is a scam. Techniques detected: Authority, Urgency.''} It baselines explanations that include the PT prediction $\mathbf{z}$ and scam prediction $\hat{y}$ but not the gold format.

    \item \textbf{Shuffle Gold} assigns each message a randomly selected gold explanation from a different message. Specifically, for each message $x_i$, we randomly select a gold standard explanation originally written for $x_j$ such that $j \neq i$. We expect low AlignScore (faithfulness), as the detector output for $x_i$ does not correspond to the explanation for $x_j$, yet high BERTScore (style), since stylistic consistency is maintained across gold explanations.
\end{icompact}
\input{tables/explanation_quality}

\paragraph{Metric-Based Evaluation.}
Table~\ref{tab:explainer_eval} shows that \sys achieves the highest AlignScore, indicating strong factual grounding in detector outputs. For BERTScore, \sys even outperforms Shuffle Gold, meaning its explanations match the style of gold references as closely as gold explanations match one another, while remaining input-aligned. In contrast, {Just PT} performs poorly on style.

\paragraph{Human Audit.}
We manually inspected 30 randomly sampled explanations. In terms of style, all explanations (100\%) adhered to the expected format. For faithfulness, 96.7\% of explanations exactly matched the PTs predicted by the detector, with only one case including an additional PT that was not identified by the detector's reasoning trace.

%% file: tables/psyscam_perf.tex
\begin{table}[t]
\centering
\footnotesize
\caption{\textbf{RQ1 - Detection performance.} Comparison of \sys against teacher, commercial, and baseline models on the PsyScam dataset. All commercial models are evaluated with reasoning/thinking enabled.}
\label{tab:psyscam_perf}
\setlength{\tabcolsep}{9.5pt}
\vspace{-0.1in}
\begin{tabular}{llccc}
\toprule
\textbf{Model} & \textbf{Size} & \textbf{F1 ($\uparrow$)} & \textbf{Precision} & \textbf{Recall} \\
\midrule
\rowcolor{sectionbg}
\multicolumn{5}{l}{\textit{Teacher Model (Reference)}} \\
gpt-oss & 120B & .840 & .739 & .973 \\
\addlinespace[3pt]
\rowcolor{sectionbg}
\multicolumn{5}{l}{\textit{Commercial Models}} \\
GPT-5.1           & -- & .922 & .914 & .931 \\
GPT-5-mini        & -- & .835 & .727 & .979 \\
Gemini-2.5-pro    & -- & .870 & .784 & .976 \\
Haiku-4.5         & -- & .757 & .632 & .944 \\
\addlinespace[3pt]
\rowcolor{sectionbg}
\multicolumn{5}{l}{\textit{Zero-Shot}} \\
Qwen3       & 0.6B & .666 & .889 & .532 \\
Qwen3       & 1.7B & .765 & .623 & .989 \\
DeepSeek-R1 & 1.5B & .532 & .787 & .402 \\
Gemma3      & 1B   & .701 & .542 & .992 \\
Llama3.2    & 1B   & .664 & .715 & .620 \\
\addlinespace[3pt]
\rowcolor{sectionbg}
\multicolumn{5}{l}{\textit{Fraud R1 Helpful Assistant}} \\
Qwen3       & 0.6B & .413 & .926 & .266 \\
Qwen3       & 1.7B & .812 & .730 & .915 \\
DeepSeek-R1 & 1.5B & .638 & .561 & .739 \\
Gemma3      & 1B   & .679 & .515 & .997 \\
Llama3.2    & 1B   & .123 & .833 & .067 \\
\addlinespace[3pt]
\rowcolor{sectionbg}
\multicolumn{5}{l}{\textit{\textbf{\sys (Ours)}}} \\
Qwen3       & 0.6B & .804 & .730 & .894 \\
Qwen3       & 1.7B & {.891} & .843 & .944 \\
DeepSeek-R1 & 1.5B & .713 & .635 & .811 \\
Gemma3      & 1B   & .724 & .636 & .840 \\
Llama3.2    & 1B   & .737 & .725 & .750 \\
\bottomrule
\end{tabular}
\vspace{-0.1in}
\end{table}

%% file: tables/leave_one_out.tex
\begin{table*}[h]
\centering
\footnotesize
\caption{\textbf{RQ1 - Out-of-domain (OOD) generalization performance.} \sys outperforms vanilla fine-tuning and non-LLM baselines on OOD datasets, demonstrating cross-domain transferability. All values are F1 scores evaluated in leave-one-out settings. \open~= no task-specific training; \full~= trained/fine-tuned on LOO setting (Section~\ref{sec:generalization}).}
\vspace{-0.05in}
\setlength{\tabcolsep}{6.5pt}
\begin{tabular}{l|c|cc|ccc|ccc|ccc}
\toprule
\textbf{Method} & \textit{Teacher}~\open & \multicolumn{2}{c|}{\textit{Non-LLM}~\full} & \multicolumn{3}{c|}{\textit{Zero-Shot}~\open} & \multicolumn{3}{c|}{\textit{Vanilla FT}~\full} & \multicolumn{3}{c}{\textit{\sys}~\full} \\
\cmidrule(lr){2-2} \cmidrule(lr){3-4} \cmidrule(lr){5-7} \cmidrule(lr){8-10} \cmidrule(lr){11-13}
\textbf{Model} & gpt-oss & SVM & RoBERTa & Qwen3 & Qwen3 & DS-R1 & Qwen3 & Qwen3 & DS-R1 & Qwen3 & Qwen3 & DS-R1 \\
& 120B & & & 0.6B & 1.7B & 1.5B & 0.6B & 1.7B & 1.5B & 0.6B & 1.7B & 1.5B \\
\midrule
PsyScam & .836 & .666 & .683 & .641 & .755 & .612 & .688 & .700 & \textbf{.693} & \textbf{.767} & \textbf{.762} & .691 \\
EPhishLLM & .925 & .455 & .100 & .176 & \textbf{.794} & .141 & .325 & .136 & .032 & \textbf{.774} & .705 & \textbf{.636} \\
Romance & .836 & .686 & .658 & .478 & .784 & .277 & .740 & .755 & \textbf{.651} & \textbf{.842} & \textbf{.800} & .537 \\
\bottomrule
\end{tabular}
\vspace{-0.1in}
\label{tab:generalization-gap}
\end{table*}

%% file: tables/ood_failure_modes.tex
\begin{table}[t]
\centering
\footnotesize
\setlength{\tabcolsep}{10.5pt}
\caption{\textbf{RQ1 - OOD precision/recall failure modes.} Vanilla FT shows a more extreme precision–recall imbalance than \sys on EPhishLLM.}
\vspace{-0.1in}
\label{tab:failure-modes}
\begin{tabular}{l|cc|cc}
\toprule
& \multicolumn{2}{c|}{\textbf{Vanilla FT}} & \multicolumn{2}{c}{\textbf{\sys}} \\
 \textbf{Model} & Prec & Recall & Prec & Recall \\
\midrule
 Qwen3-0.6B & 1.00 & .19 & .94 & .66 \\
 Qwen3-1.7B & 1.00 & .07 & .98 & .55 \\
DeepSeek-R1-1.5B & 1.00 & .02 & .67 & .61 \\
\bottomrule
\end{tabular}
\vspace{-0.1in}
\end{table}

%% file: tables/fnr-by-pt-band.tex
\begin{table*}[t]
\centering
\footnotesize
\setlength{\tabcolsep}{9.5pt}
\caption{\textbf{RQ1 - FNR on Adaptive Low PT Scams}. OR: Fisher exact odds ratio of a miss at $\le\!2$ PTs vs.\ above, $p$ two-sided. F1 and FPR are overall, on the full test split. No detector, PT-guided or not, misses low-PT scams more often.}
\label{app:tab:fnr-by-pt-band}
\vspace{-0.1in}
\begin{tabular}{l c ccccc cc cc}
\toprule
 & & \multicolumn{5}{c}{FNR by number of annotated PTs}
   & \multicolumn{2}{c}{Low ($\le\!2$) vs.\ high ($>\!2$)}
   & \multicolumn{2}{c}{Overall} \\
\cmidrule(lr){3-7} \cmidrule(lr){8-9} \cmidrule(lr){10-11}
Detector & Uses PTs & 0--1 & 2 & 3 & 4 & 5+ & OR & $p$ & F1 & FPR \\
 & & \scriptsize$n{=}12$ & \scriptsize$n{=}34$ & \scriptsize$n{=}124$
   & \scriptsize$n{=}186$ & \scriptsize$n{=}20$ & & & & \\
\midrule
Zero-shot prompting 1.7B  & \open & .000 & .000 & .032 & .000 & .000 & 0.00\rlap{$^{\dagger}$} & 1.00 & .765 & .637 \\
Teacher gpt-oss-120B      & \full & .083 & .029 & .056 & .022 & .000 & 1.32 & .67 & .839 & .357 \\
\sys{} 0.6B               & \full & .083 & .088 & .121 & .113 & .000 & 0.78 & .80 & .804 & .351 \\
\sys{} 1.7B               & \full & \textbf{.000} & .029 & .089 & .043 & .050 & \textbf{0.34} & .49 & \textbf{.891} & .187 \\
\bottomrule
\end{tabular}
\raggedright\scriptsize
$^{\dagger}$OR$=0$: no misses in the low-PT band ($0/46$).
\vspace{-0.1in}
\end{table*}

%% file: figures/pt_correctness/pt_correctness.tex
\begin{figure}[t]
    \centering
    \includegraphics[width=0.9\columnwidth]{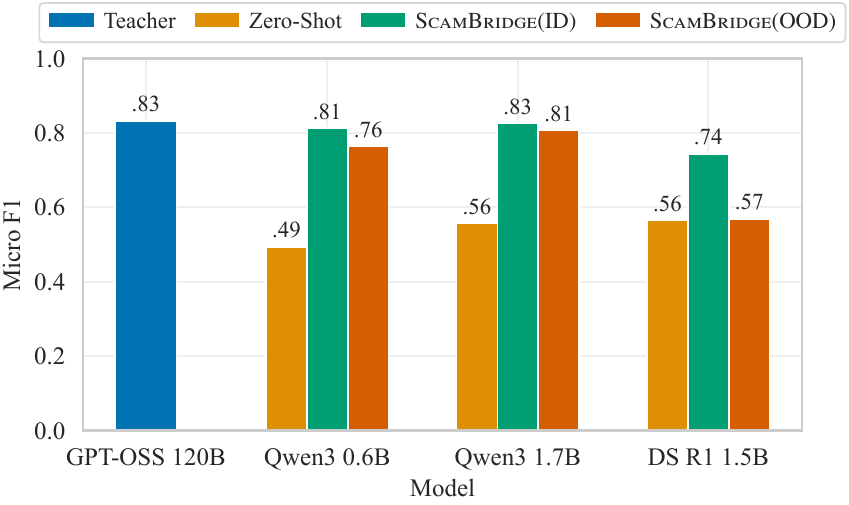}
    \vspace{-0.1in}
    \caption{\textbf{RQ1 - PT Reasoning Ability.} \sys closes the gap between SLMs and the 120B teacher for ID and OOD. 
    }
    \label{fig:pt-correctness}
    \vspace{-0.2in}
\end{figure}

%% file: figures/precision_recall_plane/precision_recall_plane.tex
\begin{figure}[t]
    \centering
    \includegraphics[width=0.8\columnwidth]{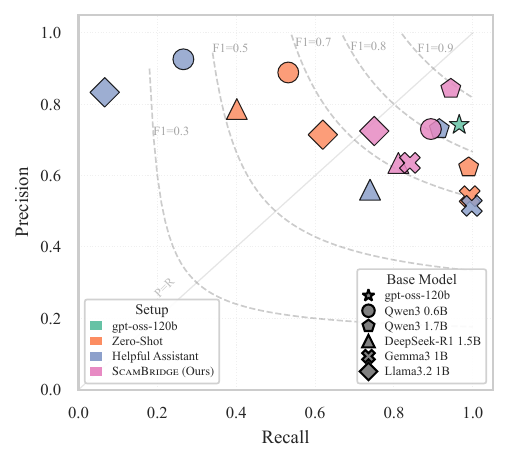}
    \vspace{-0.1in}
    \caption{\textbf{RQ1 - Precision-recall trade-offs across base models and setups.} Each color indicates the experimental setup, while marker shape denotes the base model architecture. Dashed curves represent F1 iso-contours, where points along each curve achieve equivalent F1 scores. The diagonal line marks where precision equals recall.
    }
    \label{fig:precision_recall_plane}
    \vspace{-0.1in}
\end{figure}

%% file: eval_user_study.tex
\subsubsection{Effectiveness: User Study}
\label{sec:user_study}
\input{figures/user_study_pipeline/user_study_pipeline}

\paragraph{Study Design and Participants.}
\label{sec:study-design}
We conducted an online randomized study in which feedback condition was assigned between subjects and evaluation phase was measured within participants. The study tested whether explanations provided during training improve subsequent unaided scam recognition. Participants completed an eight-item baseline evaluation, ten training trials with condition-specific feedback, and an eight-item post-training evaluation. Both evaluation phases contained four scam and four benign messages and provided no alert, explanation, or correctness feedback. Figure~\ref{fig:user_study_pipeline} summarizes the procedure.

We drew scam messages from PsyScam~\cite{ma-etal-2025-psyscam} and matched them with topic- and scenario-matched benign counterparts. Training contained five scam and five benign messages. The training pool comprised 100 scam messages selected to collectively cover all nine PTs and their 100 paired benign messages. In the scam trials participants saw, Authority and Impersonation, Urgency and Scarcity, and Pretext and Trust appeared in all training scams and in 86-89\% of evaluation scams; Phantom Riches and Fear and Intimidation appeared in 60\% of training scams and 86-89\% of evaluation scams; Reciprocity appeared only in evaluation scams (25\%); and Liking, Consistency, and Social Proof appeared in at most 2.1\% of scam trials. More details can be found in Appendix~\ref{appendix:user_supp}.

\begin{table}[t]
\centering
\footnotesize
\setlength{\tabcolsep}{20pt}
\caption{\textbf{RQ2 - Selected demographic} characteristics.}
\label{tab:select_demographics}
\vspace{-0.1in}
\begin{tabular}{@{}lr@{\hspace{15pt}}lr@{}}
\toprule
\textbf{Age} & \textbf{N (\%)} &
\textbf{Education} & \textbf{N (\%)} \\
\midrule
18--24 & 25 (12.8) & High school & 22 (11.2) \\
25--34 & 36 (18.4) & Some college & 66 (33.7) \\
35--44 & 31 (15.8) & Bachelor's degree & 76 (38.8) \\
45--54 & 33 (16.8) & Graduate degree & 32 (16.3) \\
55--64 & 45 (23.0) & & \\
65+ & 26 (13.3) & & \\
\bottomrule
\end{tabular}
\vspace{-0.15in}
\end{table}

\paragraph{Recruitment and Screening.}
We recruited U.S.-based Prolific participants with at least five prior submissions and a 99\% approval rate. Participants received \$2 base compensation and a \$0.10 bonus for each correct evaluation response. Participants earned \$3.31 on average for a mean completion time of 10.3 minutes (about \$19 per hour). We collected 198 responses and excluded two incomplete submissions under the study's quality-control criteria, leaving 196 participants (Control: 66; Plain: 65; PT: 65). Table~\ref{tab:select_demographics} summarizes age and education, tested as moderators given their relevance to scam recognition and adequate subgroup sizes. Other demographics appear in Appendix~\ref{appendix:user_supp}.

\paragraph{Procedure.}
After consent and task instructions, participants classified SMS messages, emails, and phone-call transcripts as scam or benign. Participants saw only the message text, including any URLs written in it, without sender identity, clickable links, email headers, attachments, or platform metadata (Appendix Figure~\ref{fig:user_study_screenshots}). Labels follow message construction: scam messages come from PsyScam, and benign messages are LLM-generated counterparts written to be legitimate in the same scenario (Appendix~\ref{app:sec:dataset}). During the baseline and post-training evaluations, participants also reported confidence from 0 to 100. During training, the system revealed the correct label after each response and displayed feedback according to one of three randomly assigned conditions:
\begin{icompact}
    \item \emph{Control (alert only):} the correct scam or benign label, without an explanation;
    \item \emph{Plain explanation:} a free-form, non-PT explanation of why the message was scam or benign, generated by GPT-5~\cite{singh2025openaigpt5card};
    \item \emph{PT-based explanation:} a \sys-style explanation grounded in the message's psychological techniques (PTs).
\end{icompact}
The ground-truth label for Control and generated Plain and PT-based explanations were both manually verified by human reviewers and a separate LLM judge for correctness. Three reviewers checked all 100 message-explanation pairs for PT-evidence alignment and explanation-label consistency, without disagreements; substring checks verified PT-name coverage. The style of the PT-based explanation is described in Section~\ref{sec:explainer}, and an example of a scam message with explanations is shown in Appendix Figure~\ref{fig:example-explanations}.

\paragraph{Detection Outcomes.}
\label{sec:user-study-outcomes}

Scam-detection accuracy is our primary outcome. We report participant-level changes within each condition and compare improvements across conditions using a trial-level difference-in-differences (DiD) model~\cite{bertrand2004trust}. We further decompose accuracy into false-positive and false-negative rates and examine response time.

\begin{table*}[t]
\centering
\footnotesize
\setlength{\tabcolsep}{4.3pt}
\caption{\textbf{RQ2 -  Participants' scam-detection accuracy before and after training.} Panel A reports participant-level accuracy percentages; condition was assigned between subjects and phase was measured within participants. $\Delta$ denotes the within-participant change from baseline to post-training evaluation within that condition. $t(df)$, $p$, and Cohen's $d_z$ are from two-tailed paired-samples $t$-tests comparing baseline and post-training scores. Panel B reports two-sided trial-level DiD contrasts from a logistic mixed-effects model with crossed random intercepts for participant and source-message ID; $OR>1$ indicates greater improvement for the first condition. Holm-adjusted $p$-values are reported for the two planned PT contrasts; the Plain-Control row reports an unadjusted $p$-value. Significant results are highlighted in \textbf{bold}.}
\label{tab:user_study_main_accuracy}
\vspace{-0.1in}
\noindent
\begin{minipage}[t]{0.49\textwidth}
\vspace{0pt}
\centering
\textbf{Panel A: Condition-level change}\\[2pt]
\begin{tabular}{@{}lccccccc@{}}
\toprule
Group & $n$ & Baseline & Post & $\Delta$ (pp) &
$t(df)$ & $p$ & $d_z$ \\
\midrule
Control & 66 & 80.30 & 79.73 & -0.57 &
-0.280(65) & .780 & -0.034 \\
Plain & 65 & 83.85 & 85.58 & +1.73 &
0.837(64) & .406 & 0.104 \\
\textbf{PT} & \textbf{65} & \textbf{79.42} &
\textbf{84.23} & \textbf{+4.81} & \textbf{2.394(64)} &
\textbf{.020} & \textbf{0.297} \\
\bottomrule
\end{tabular}
\end{minipage}\hfill%
\begin{minipage}[t]{0.49\textwidth}
\vspace{0pt}
\centering
\textbf{Panel B: Trial-level DiD contrasts}\\[2pt]
\setlength{\tabcolsep}{10pt}
\begin{tabular}{@{}lcccc@{}}
\toprule
Contrast & $OR$ & 95\% CI & $p$ & Holm $p$ \\
\midrule
\textbf{PT - Control} & \textbf{1.529} &
\textbf{[1.18, 1.99]} & \textbf{.0015} & \textbf{.0030} \\
PT - Plain & 1.281 & [0.88, 1.87] & .1984 & .1984 \\
Plain - Control & 1.194 & [0.91, 1.57] & .2004 & -- \\
\bottomrule
\end{tabular}
\end{minipage}

\vspace{-0.15in}
\end{table*}

\noindent\textbf{Detection Performance.} Table~\ref{tab:user_study_main_accuracy} summarizes overall detection performance. PT participants improved by 4.81 percentage points (pp) from baseline ($p=.020$), compared with 1.73 pp for Plain and $-0.57$ pp for Control. Panel B compares these changes using a trial-level logistic mixed-effects DiD model over 3,136 decisions from 196 participants, with fixed effects for phase, condition, and their interaction and crossed random intercepts for participant and source-message ID. PT improved more than Control ($OR=1.53$, Holm $p=.003$), while the PT-versus-Plain contrast was positive but not significant ($OR=1.28$, 95\% CI $[0.88, 1.87]$). Therefore, PT-based explanations improved detection performance more than label-only feedback, but did not significantly outperform Plain explanations.

\begin{table}[t]
\centering
\footnotesize
\setlength{\tabcolsep}{8pt}
\caption{\textbf{RQ2 - Participants' false-positive and false-negative rates.} Values are condition means of participant-level rates computed from four benign (FPR) or four scam (FNR) trials per phase. $\Delta$ is the mean within-participant baseline-to-post change (pp).}
\label{tab:user_study_error_types}
\vspace{-0.1in}
\begin{tabular}{@{}lrrrrrr@{}}
\toprule
 & \multicolumn{3}{c}{FPR} & \multicolumn{3}{c}{FNR} \\
\cmidrule(lr){2-4}\cmidrule(lr){5-7}
Condition & Base & Post & $\Delta$ & Base & Post & $\Delta$ \\
\midrule
Control & 27.27 & 29.17 & +1.89 & 12.12 & 11.36 & -0.76 \\
Plain & 26.92 & 23.46 & -3.46 & 5.38 & 5.38 & +0.00 \\
PT & 30.00 & 23.46 & -6.54 & 11.15 & 8.08 & -3.08 \\
\bottomrule
\end{tabular}
\vspace{-0.3in}
\end{table}

\paragraph{False Positives and False Negatives.}
Table~\ref{tab:user_study_error_types} decomposes errors into false-positive and false-negative rates. The PT group's FPR decreased by 6.54 pp, while Control increased by 1.89 pp. The PT-versus-Control change contrast was $-8.43$ pp (95\% CI $[-18.79, 1.93]$, $p=.110$), and the trial-level model estimated a false-alarm odds ratio of 0.65 ($p=.090$). The PT group's FNR decreased by 3.08 pp; the PT-versus-Control contrast was $-2.32$ pp (95\% CI $[-8.72, 4.09]$, $p=.475$). Numerically, the PT group's accuracy gain came more from reducing false alarms than missed scams.

\paragraph{Response Time.}
After excluding trials below 0.5 seconds or above 120 seconds, participant-level mean response time decreased from 20.13 to 14.96 seconds in Control, 19.29 to 15.37 seconds in Plain, and 20.81 to 15.30 seconds in PT (all within-condition $p<.001$). Response-time changes did not differ across conditions (ANOVA $p=.342$; all pairwise $p\geq.179$), indicating a general practice effect across the three feedback styles. We also summarize decision quality using decisions that were correct, completed within the pooled median response time (13.8 seconds), and made with at least 66\% confidence. The proportion of these decisions increased by 11.4 pp for Control, 13.0 pp for Plain, and 16.6 pp for PT, with PT showing the largest numerical increase.


\paragraph{Subgroup Analysis.}
\label{sec:accessibility}
We examine whether training effects vary with age, education, or baseline scam-recognition proficiency. Moderation tests use one logistic model of post-training trial correctness with condition interactions for age, education, baseline score, and message class. PT produced positive mean gains across all three age groups (3.12-5.88 pp) and both education groups (4.64 pp and 5.00 pp), and training effects did not differ reliably by age or education ($p_{\mathrm{Holm}}=.159$ for both). Training effects varied with baseline proficiency ($p_{\mathrm{Holm}}=.031$), but the heterogeneity was concentrated in the $8/8$ ceiling group, whose participants could not improve further: excluding this group yielded omnibus $p_{\mathrm{Holm}}=.190$. Overall, apart from the $8/8$ ceiling group, these subgroup analyses do not show significant differences in training effects. More details can be found in Appendix~\ref{app:sec:subgroup}.

\paragraph{User Perception and Preference.}
\label{sec:user-perception}
Participants rated only their assigned feedback style for helpfulness, understanding, and trustworthiness. After that, they viewed all three styles and selected a preferred version.

\begin{table}[t]
\centering
\footnotesize
\setlength{\tabcolsep}{6pt}
\caption{\textbf{RQ2 -  Participants' confidence before and after training.} Values are participant-level means on a 0-100 scale; condition was assigned between subjects and phase was measured within participants. $\Delta$ denotes the within-participant change from baseline to post-training evaluation within that condition. $t(df)$, $p$, and Cohen's $d_z$ are from two-tailed paired-samples $t$-tests comparing baseline and post-training scores. Significant rows ($p<.05$) are highlighted in \textbf{bold}. Direct between-condition changes are reported in the text.}
\label{tab:rq2_confidence}
\vspace{-0.1in}
\begin{tabular}{@{}lcccccc@{}}
\toprule
Group & Baseline & Post & $\Delta$ & $t(df)$ & $p$ & $d_z$ \\
\midrule
Control & 81.20 & 80.63 & $-0.57$ & $-0.574(65)$ & .568 & $-.071$ \\
\textbf{Plain} & \textbf{83.65} & \textbf{86.05} & $\mathbf{+2.40}$ & $\mathbf{2.125(64)}$ & \textbf{.037} & $\mathbf{.264}$ \\
PT & 80.66 & 82.56 & $+1.90$ & $1.769(64)$ & .082 & $.219$ \\
\bottomrule
\end{tabular}
\vspace{-0.12in}
\end{table}

\paragraph{Confidence and Calibration.}
Table~\ref{tab:rq2_confidence} reports confidence before and after training. Plain confidence increased by 2.40 points and PT confidence by 1.90 points. In direct change contrasts, Plain-versus-Control was 2.97 points (95\% CI $[0.00, 5.94]$, $p=.050$) and PT-versus-Control was 2.47 points (95\% CI $[-0.42, 5.36]$, $p=.093$). Brier-score changes were similar across conditions (PT-versus-Control $p=.151$; Plain-versus-Control $p=.852$), indicating clearer changes in confidence than in calibration.

\input{figures/rq3/rq3.tex}
\paragraph{Helpfulness, Understanding, Trust.}
Figure~\ref{fig:user-perception} compares helpfulness, understanding, trustworthiness, and preference. Helpfulness ($p=.498$), understanding ($p=.174$), and trustworthiness ($p=.070$) ratings were similar across conditions in the omnibus Kruskal-Wallis tests. When all three styles were shown, 118 of 196 participants (60.2\%) preferred PT, 68 (34.7\%) preferred Plain, and 10 (5.1\%) preferred Control. Preference varied by assigned condition ($p=.0026$): PT was selected by 72.3\% of PT-assigned participants, 55.4\% of Plain-assigned participants, and 53.0\% of Control participants. Display position was not associated with choice ($p=.591$).

\subsubsection{User Preferences}
\label{sec:rq4}

\input{figures/rq4/rq4.tex}
To study the user preferences on the explanations, participants are shown all explanation types and asked to select their preferred format. As shown in Figure~\ref{fig:rq4}, most of participants preferred PT-based explanations over both Plain explanations and the control condition. Notably, 72.3\% of participants in the PT group preferred PT-based explanations, exceeding the overall preference rate of 60\% across all participants.

Interestingly, this preference pattern differs from the perception results in RQ2. Although participants did not rate PT explanations as more helpful during the study, they favored them when directly comparing explanation formats. However, this preference does not indicate greater detection gains: PT-based explanations did not significantly outperform Plain explanations in detection performance.

%% file: figures/user_study_pipeline/user_study_pipeline.tex
\begin{figure*}[t]
    \centering
        \includegraphics[width=1\linewidth]{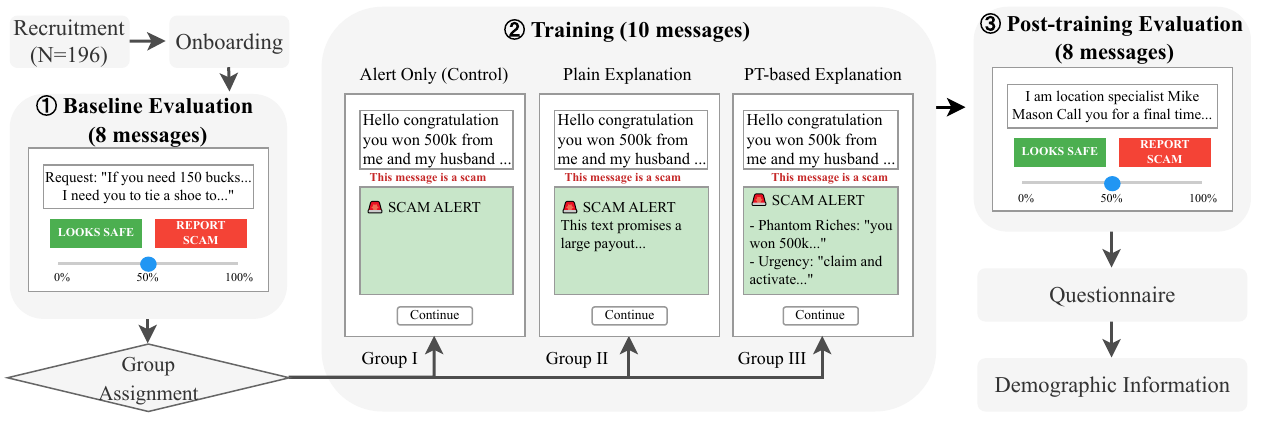}
    \vspace{-0.1in}
    \caption{\textbf{RQ2 - User study pipeline.} Participants proceed through three phases. \ding{192}~\textit{Baseline Evaluation}: classifying 8 messages without assistance to establish initial detection ability. \ding{193}~\textit{Training}: evaluating 10 messages with post-judgment feedback matching the assigned condition (alert only, plain explanation, or PT-based explanation); the ``Continue'' button was delayed to discourage immediate skipping. \ding{194}~\textit{Post-training Evaluation}: classifying 8 new messages without any alert to measure changes in unaided detection performance.  User interfaces are simplified for illustration; the actual study interface is shown in Appendix Figure~\ref{fig:user_study_screenshots}.}  
    \label{fig:user_study_pipeline}
    \vspace{-0.05in}
\end{figure*}

%% file: figures/rq3/rq3.tex
\begin{figure}
    \centering
    \includegraphics[width=0.8\columnwidth]{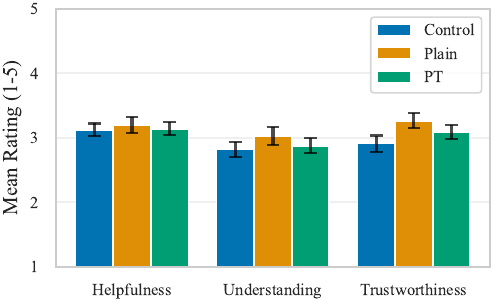}
    \vspace{-0.1in}
    \caption{\textbf{RQ2 - Perceived helpfulness, understanding, and trust.} across conditions with standard deviations. Participants rate only their assigned treatment on a 5-point Likert scale.}
    \label{fig:user-perception}
    \vspace{-0.05in}
\end{figure}

%% file: figures/rq4/rq4.tex
\begin{figure}
    \centering
    \includegraphics[width=0.8\columnwidth]{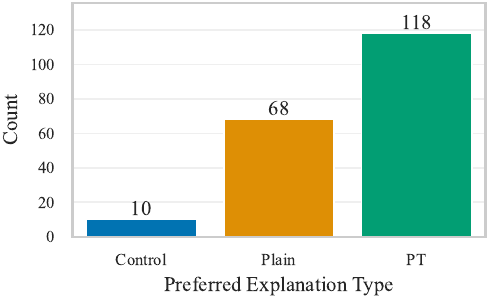}
    \vspace{-0.1in}
    \caption{\textbf{RQ2 - User preferences on PT.} PT-based explanations were preferred by a majority.}
    \label{fig:rq4}
    \vspace{-0.2in}
\end{figure}

%% file: tables/explanation_quality.tex
\begin{table}[t]
\centering
\footnotesize
\setlength{\tabcolsep}{4pt}
\caption{\textbf{RQ2 -- Explanation Quality.} AlignScore measures faithfulness to detector output; BERTScore measures semantic similarity to gold explanations. Scores are aggregated over 200 explanations.}
\vspace{-0.1in}
\label{tab:explainer_eval}
\begin{tabularx}{\columnwidth}{@{}l*{3}{>{\centering\arraybackslash}X}@{}}
\toprule
\textbf{Metric} & \textbf{Just PT} & \textbf{Shuffled Gold} & \textbf{\sys} \\
\midrule
AlignScore $\uparrow$ & 0.083 & 0.383 & \textbf{0.585} \\
BERTScore $\uparrow$ & -0.032 & 0.278 & \textbf{0.298} \\
\bottomrule
\end{tabularx}
\vspace{-0.2in}
\end{table}

%% file: eval_practical.tex
\subsection{RQ3: Deployment Feasibility}
\label{sec:practical-integration}

\input{tables/deployment_comp.tex}

\subsubsection{Model Size, Latency, and Cost}
\label{sec:model-size-latency-cost}

We analyze whether \sys is practically deployable. Table~\ref{tab:deployability} compares our system with alternative scam detection approaches across deployment-related dimensions.

\begin{table}[t]
\centering
\footnotesize
\setlength{\tabcolsep}{4pt}
\caption{\textbf{On-device deployment of the 0.6B \sys detector and explainer.} Latency is the mean time per message for the complete pipeline (detector followed by explainer), F1 is the detector's F1 on the same 100 PsyScam test messages, and memory is the app's peak footprint.}
\label{app:tab:on-device}
\vspace{-0.05in}
\begin{tabular}{@{}llccc@{}}
\toprule
\textbf{Device} & \textbf{Weights} & \textbf{Latency (s)} & \textbf{Memory (MB)} & \textbf{F1} \\
\midrule
iPhone SE (4GB) & 8-bit & 26.29 & 552 & .745 \\
iPhone 18 Pro (12GB) & 8-bit & 7.32 & 1,095 & .743 \\
iPhone 18 Pro (12GB) & 16-bit & 10.57 & 1,100 & .727 \\
Haiku-4.5 (API) & -- & 9.81 & -- & .754 \\
\bottomrule
\end{tabular}
\vspace{-0.1in}
\end{table}
\paragraph{On-Device Deployable Model Size.}
Existing language model-based scam detection systems often rely on very large models. For example, SmishX~\cite{wang2025can} requires at least Qwen-2.5-72B (47GB VRAM even after 4-bit quantization), and proprietary LLMs depend on cloud-hosted models whose sizes likely exceed 100B parameters. In contrast, \sys uses SLMs under 2B parameters. After quantization, the model requires less than 2GB of memory, making it feasible to run on consumer devices such as laptops and smartphones. On an iPhone SE (4GB RAM) and an iPhone 18 Pro (12GB RAM), the 0.6B \sys detector and explainer use at most 1.1GB of memory (Table~\ref{app:tab:on-device}, Appendix~\ref{app:sec:on-device}). Running locally also avoids sending user messages to external servers, better preserving user privacy.

\paragraph{Low Latency.}
Because \sys runs locally on a small model and does not rely on remote API calls, inference latency remains low: on a server with a single NVIDIA RTX PRO 6000 Blackwell GPU, \sys takes 1--4 seconds per message (Table~\ref{tab:deployability}). On the iPhone 18 Pro, the complete pipeline (detector followed by explainer) takes 7.32 seconds per message with F1 similar to Haiku-4.5 through its API (9.81 seconds), and 26.29 seconds on the iPhone SE. Large-model systems such as SmishX incur much higher latency (60 seconds), which limits their practicality for real-time or interactive use.

\paragraph{Low Training and Usage Cost.}
Although SLMs perform poorly in zero-shot detection (Section~\ref{sec:detection-performance}), they are efficient to fine-tune. We trained our models (\sys detectors in Table~\ref{tab:psyscam_perf}) using 593 messages (2.53M tokens) with LoRA, which costs approximately \$1.40 USD.\footnote{Cost estimated according to the fine-tuning service provider: \url{https://tinker-console.thinkingmachines.ai/billing/pricing}, accessed January 25, 2026.}

\subsubsection{Complementarity with Channel-Specific Detectors}
\label{sec:contextual-signal-complementarity}
PTs encode the manipulation semantics carried in a message's text, whereas prior work in scam and phishing detection relies on features engineered for a particular channel: authentication and reputation signals bind a message to its sender through SPF/DKIM/DMARC records, domain reputation, and phone-number reputation. In deployment, such detectors and \sys could be composed as a stack: the existing detector and the \sys detector are fused into a single classification decision, while the \sys explainer surfaces the PTs at work for user education. We therefore test complementarity of \sys in a channel where a canonical channel-specific detector's features are well defined and already performs well. We adopt PILFER~\cite{fette2007learning}, a random forest over link and markup features, on the email corpora it was designed for, as a representative instance of this composition.

\paragraph{Setup.} We follow PILFER's original evaluation setting, reproducing it on Nazario phishing~\cite{nazario} and SpamAssassin legitimate mail (Section~\ref{sec:dataset}) and implementing eight of its ten features; the two we omit depend on measurements taken at collection time and cannot be reconstructed for historical email without leaking the label. The PILFER and \sys predictions are fused at the decision level by logistic regression over their calibrated scores in logit space. All results are out-of-fold under group-aware cross-validation, with calibration and fusion parameters fit in a nested loop. Our artifact repository documents the full protocol.

\begin{table}[t]
\centering
\caption{\textbf{RQ3 - \sys and PILFER on email}. ``Raw'' and ``cal.'' denote the raw \sys prediction and its calibrated head; ``Mean'' averages the PILFER and \sys scores. PR-AUC: precision-recall area under the curve; R1\%: recall at 1\% FPR.}
\label{tab:fusion}
\vspace{-0.1in}
\footnotesize
\setlength{\tabcolsep}{7pt}
\begin{tabular}{@{}lccccc@{}}
\toprule
Method & PR-AUC & F1 & Prec. & Rec. & R\@1\% \\
\midrule
PILFER~\cite{fette2007learning} & .982 & .957 & \textbf{.975} & .940 & .924 \\
\sys (raw)          & ---  & .799 & .684 & \textbf{.962} & --- \\
\sys (cal.)         & .878 & .878 & .895 & .860 & .008 \\
\midrule
Mean ensemble       & .992 & .959 & .981 & .938 & .938 \\
Fusion              & \textbf{.993} & \textbf{.961} & .973 & .949 & \textbf{.939} \\
\bottomrule
\end{tabular}
\vspace{-0.15in}
\end{table}

\paragraph{The Layers Compose.} PILFER is the stronger detector within its own channel, outperforming \sys alone by $.10$ PR-AUC (Table~\ref{tab:fusion}), which is the expected outcome: Nazario phishing consists of HTML email with links, precisely the evidence PILFER was built to read. The \sys layer nonetheless supplies signal that PILFER does not. Fusing the two raises PR-AUC from $.982$ to $.993$ and recall at a $1\%$ false-positive rate from $.924$ to $.939$, and \sys is correct on $73\%$ of the messages PILFER misclassifies. An unweighted average of the two scores recovers most of this gain ($.992$), indicating that the effect does not depend on the learned combiner: in our email setting, a detector that already emits a score can compose with a PT layer by simple averaging. Composing \sys with a second channel-specific detector, a Phishpedia-based brand-domain checker~\cite{lin2021phishpedia}, raises PR-AUC from $.708$ (Phishpedia) and $.886$ (\sys) to $.937$ (Appendix~\ref{app:phishpedia}). These results establish complementarity in one channel with two detectors; we do not claim that the size of the fusion gain transfers to other channels or detectors. The layers do not fail on the same messages, however: \sys alone flags $34.0\%$ of \texttt{hard\_ham}, legitimate promotional mail built from the same persuasion techniques as fraud, and at a fixed $0.5$ threshold the fusion inherits part of that error ($14.3\%$ versus PILFER's $7.8\%$; Appendix~\ref{app:sec:fusion}).

\paragraph{Channel-Specific Features Do Not Transfer.} Outside email, a channel-specific detector such as PILFER is not defined. None of the SMS, romance, or generated-phishing datasets of Section~\ref{sec:evaluation} carry markup, so anchor-text mismatch, HTML structure, and JavaScript are undefined on every message, and PILFER's eight features are jointly defined on none of them (Appendix~\ref{app:coverage}). We expect the layer above to behave the same way, as a sender-reputation model built for email relies on signals that a dating platform does not expose. Each channel exposes contextual signals of its own, yet each demands separate access, feature engineering, and training. Consequently, PILFER cannot serve as a domain-general baseline, and the composition we demonstrate on email must be re-instantiated per channel. \sys, by contrast, classifies scams from message text alone and explains every decision at the PT level.

%% file: tables/deployment_comp.tex
\begin{table}[t]
\centering
\scriptsize
\setlength{\tabcolsep}{2pt}
\renewcommand{\arraystretch}{1.08}
\caption{\textbf{RQ3 - Deployability Analysis.} Comparison of scam detection methods across deployment-critical dimensions (\full = supported, \open = not supported). \sys combines lightweight architecture with strong generalization and PT-grounded explanations. Note that the size of commercial LLMs is mostly undisclosed, but we make a reasonable assumption that they exceed 100B.}
\label{tab:deployability}
\vspace{-0.1in}
\begin{tabularx}{\linewidth}{@{}l*{7}{>{\centering\arraybackslash}X}@{}}
\toprule
\textbf{Method} & \shortstack{\textbf{Size}\\\textbf{(B)}} & \shortstack{\textbf{Latency}\\\textbf{(s)}} & \shortstack{\textbf{Explana-}\\\textbf{tion}} & \shortstack{\textbf{Edge}\\\textbf{Deploy}} & \textbf{Privacy} & \shortstack{\textbf{General-}\\\textbf{ization}} & \textbf{Training} \\
\midrule
Prompting API LLMs & $>$100 & 2--10 & \open & \open & \open & \full & \open \\
Prompting local SLMs & 0.6--2 & 1--4 & \open & \full & \full & \full & \open \\
SLM Label-only FT & 1--2 & 1--4 & \open & \full & \full & \open & \full \\
SmishX~\cite{wang2025can} & 70+ & $\sim$60 & \half & \open & \half & \half & \open \\
\textbf{\sys} & 0.6--2 & 1--4 & \full & \full & \full & \full & \full \\
\bottomrule
\end{tabularx}
\vspace{-0.2in}
\end{table}

%% file: related_work.tex
\section{Related Work}

\label{sec:related}

\paragraph{Feature-Based Detection.}
Traditional scam-detection methods use metadata signals, such as sender identity, account behavior, and temporal patterns~\cite{lee2012warningbird,mustafa2016end}, or handcrafted content features derived from URLs, lexical patterns, sender and content cues, and domain-specific heuristics~\cite{fette2007learning,10224954,jain2020novel}. Several phishing studies further incorporate psychological signals into feature-based classifiers. Li et al.~\cite{li2020detection} and Valecha et al.~\cite{valecha2022phishing} use persuasion principles as features for phishing-email detection, while Yao et al.~\cite{yao2025psychological} analyze cognitive biases in phishing emails and incorporate them into phishing classification. \textit{In contrast, \sys uses PTs as structured reasoning evidence for detection across different scam domains rather than as engineered features for a domain-specific classifier.}

\paragraph{Language-Model-Based Detection.}
Recent work uses LLMs to reason directly over message content and classify scams~\cite{desolda2025apollo,chataut2024can,yang-etal-2025-fraud}. Other systems combine LLM classification with external evidence retrieval. Wang et al.~\cite{wang2025can}, for example, use agentic LLMs to extract entities such as brands and URLs, retrieve evidence through web searches and database queries, and reason over the resulting evidence using Chain-of-Thought prompting~\cite{wei2022chain}. Such systems commonly rely on commercial APIs or large language models during inference. Unlike these LLM-based pipelines, \textit{\sys distills PT-grounded reasoning into small detector and explainer models designed for resource-constrained deployment.}

\paragraph{PTs in Scam Content.}
Psychological influence strategies have been extensively studied in persuasion research. The Persuasion Knowledge Model~\cite{Friestad1994ThePK} explains how people recognize and respond to persuasion attempts, while Cialdini's Principles of Persuasion~\cite{cialdini2007influence} identify six common strategies: \textit{Authority}, \textit{Reciprocity}, \textit{Consistency}, \textit{Social Proof}, \textit{Liking}, and \textit{Scarcity/Urgency}. Building on this taxonomy, Ma et al.~\cite{ma-etal-2025-psyscam} define nine techniques for scam contexts by adding \textit{Fear and Intimidation}, \textit{Phantom Riches}, and \textit{Pretext and Trust}, drawing on prospect theory~\cite{kahneman2013prospect} and the Elaboration Likelihood Model~\cite{petty2012communication}. We refer to these strategies collectively as Psychological Techniques (PTs). Prior studies document PTs in phishing, misinformation, and scam messages~\cite{lumen,akbar2014analysing,wright2014research}, develop models to identify them~\cite{lumen,ma-etal-2025-psyscam}, and study their effects on human susceptibility~\cite{wright2014research,lawson2017interaction,van2019cognitive} and LLM behavior~\cite{zeng2024johnny}. Separate work develops user-facing interventions to help users recognize phishing messages~\cite{althobaiti2021dont,lainURL,champa2025catch}; Saka et al.~\cite{saka2025judging}, for example, show that advice specific to an email improves phishing detection more than generic advice, while inaccurate advice reduces detection accuracy. Different from these descriptive, predictive, or attack-oriented uses, \textit{\sys uses PTs defensively as a shared representation for model reasoning and human-facing explanations, and evaluates whether the same PT evidence improves both model detection and human scam recognition.}

%% file: conclusion.tex

\section{Limitations and Conclusion}


\paragraph{Limitations.}
Our user study tests only short-term gains in detection performance within a single session, with U.S.-based Prolific participants who saw only the message text and labels that follow message construction. \sys flags 18.7\% of benign PsyScam messages, often because their legitimacy depends on the sender, phone number, or link (Section~\ref{sec:ablations-failure-analysis}). All datasets and study materials are in English, and PT usage may differ across languages and cultures. We evaluate composition only on email and on-device latency (7--26 seconds per message) only on two iPhones.

\paragraph{Conclusion.}
This paper presents a unified framework that uses PTs to improve automated detection and users' recognition of online scams. PTs such as urgency and authority recur across domains and reveal how messages manipulate recipients, helping models generalize beyond content-specific cues and teaching users transferable warning signs. We develop \sys, a detect-then-explain framework that trains SLMs under 2B parameters to learn PT-grounded reasoning using PT categories, their supporting message spans, and message-specific contextual interpretations for scam detection and explanation generation.
Specifically, \sys (i) improves cross-domain detection by guiding models to reason about PTs before classification, increasing out-of-distribution F1 by 19.9 percentage points over vanilla fine-tuning; (ii) provides PT-structured explanations that improve users' short-term detection performance ($p=0.02$) and are preferred by 118 of 196 participants in our user study (with 5,096 message-level trials); and (iii) supports edge deployment, matching commercial model performance with at least 200$\times$ fewer parameters and 26$\times$ lower inference latency on a server GPU, while using only message text to complement channel-specific detectors without additional feature engineering. We release \sys as an open-source tool to support real-world deployment, user-facing scam education, and future longitudinal studies across broader populations.

%% file: ethical.tex
\section{Ethical Considerations}

\paragraph{Stakeholder Analysis and Process Impact.}
Our work involves three primary stakeholder groups. 

\noindent\emph{(i) Study Participants}: Individuals who took part in our user study and were exposed to scam messages. The study protocol was reviewed by the Institutional Review Board (IRB) and received an exempt determination. Participants provided informed consent, were compensated at the equivalent of at least \$12 per hour, and could discontinue participation at any time. To reduce potential distress, each message was capped at 120 words.

\noindent\emph{(ii) Data Subjects}: Individuals whose scam reports appear in public datasets.

\noindent\emph{(iii) Practitioners and End Users}: Security analysts, platform moderators, and general users who may rely on scam detection systems for decision support.

\paragraph{Impact of the Research.}

\noindent\emph{(i) Positive Impacts: {Improved User Protection}.} Modeling psychological techniques (PTs) and integrating them into scam detection and explanation systems not only makes the system perform better, but also supports users in recognizing scams and understanding the reasoning behind system outputs, potentially improving informed decision-making.

\noindent\emph{(ii) Negative Impacts: Potential for Misuse.} Structured descriptions of manipulation techniques could, in principle, be misused by adversaries. However, these techniques are already extensively documented in prior literature~\cite{cialdini2007influence, ma-etal-2025-psyscam}, and our work enables at-scale protection through deployable detection systems.

\paragraph{Mitigation (Implemented).}

\noindent\emph{(i) Data Handling}: Our datasets derive from three public sources: PsyScam (public scam reports where reporters consented to publication), Romance (publicly available scam archives and anonymized dating app data), and EPhishLLM (fully synthetic). No personally identifiable information from original victims is retained.

\noindent\emph{(ii) System Role Design}: \sys is designed as a decision-support tool rather than an autonomous agent capable of calling external tools or making decisions on behalf of users, thereby preserving user agency in final judgments.

\paragraph{Justification for Research.}
Online scams cause substantial financial and psychological harm. Our work translates this knowledge into deployable detection and explanation systems that enhance user awareness and protection. We believe that the societal benefits of improving scam detection and user education outweigh the dual-use risks, particularly when conducted under ethical review and careful deployment.

%% file: openscience.tex
\section*{Open Science}
We release our code, predictions, measurements, user study materials (Prolific study 8LRSAX), and model weights on Zenodo (\url{https://zenodo.org/records/25133880}). We provide access for all datasets used in this study. 2,958/3,458 data samples are included directly in our Zenodo archive. For the 500 benign samples in Romance drawn from the SwipeStats research dataset, redistribution is not explicitly authorized. Our archive's \texttt{README.md} therefore provides instructions for requesting the specific subset used in this study directly from SwipeStats at \url{https://www.swipestats.io/research}.

%% file: appendix.tex
\appendix
\renewcommand{\topfraction}{0.9}\renewcommand{\dbltopfraction}{0.75}\renewcommand{\textfraction}{0.07}\renewcommand{\dblfloatpagefraction}{0.85}
\tcbset{every box/.append style={leftright skip=2pt}}
\section{Model Serving}
\label{appendix:model-serving}

\paragraph{Hardware and Quantization.} We serve all open-weight models with Ollama~\cite{ollama} on a server with an AMD EPYC 9334 32-Core Processor, Ubuntu 22.04.5 LTS, and four NVIDIA RTX PRO 6000 Blackwell Workstation Edition GPUs, using a single GPU for inference. We use the 4-bit (MXFP4) release of gpt-oss-120b provided by OpenAI~\cite{openai2025gptoss120bgptoss20bmodel}, which fits on one GPU; all other models, before and after fine-tuning, use full precision (BF16). We cache the PT-guided system prompt, which is constant across messages.

\paragraph{Hyperparameters.} We adopt the default hyperparameters for generation from Ollama~\cite{ollama}, with max tokens = 4096. For the Qwen3 family of models, we use temperature = 0.6, top-p = 0.95, and top-k = 20; for Gemma3, temperature = 1.0, top-p = 0.95, and top-k = 64; for DeepSeek-R1, temperature = 0.6 and top-p = 0.95; and for the teacher model gpt-oss-120b, temperature = 0.9, top-p = 0.9, and medium reasoning effort. Detector LLMs use Ollama's structured outputs (constrained decoding) to emit JSON with a \texttt{features} field mapping each PT to its evidence and a binary \texttt{scam} field.

\section{Dataset Details}
\label{app:sec:dataset}

\paragraph{PsyScam.} We removed one of PsyScam's 730 scam messages due to quality concerns and prompted Gemini-2.5-Pro~\cite{gemini_2_5_pro_2025} to generate one ham message for each scam message on the same platform and topic. Multiple LLM judges, including Gemini-2.5-Flash and GPT-4o, evaluated the generated samples, followed by manual verification.

\paragraph{Romance.} We construct a romance-scam dataset with 500 scam messages from a public repository maintained by Dating~`n~More\footnote{Scam list: \url{https://scamdigger.com/}} and 500 non-scam messages from Swipestats, a dating data visualization platform.\footnote{Swipestats: \url{https://www.swipestats.io/}}

\paragraph{EPhishLLM.} This dataset is derived from E-PhishGEN~\cite{pajola2025phishgen}, an LLM-based framework for generating synthetic phishing-email datasets. E-PhishGEN first generates company information and employee profiles, then produces phishing and benign email variants conditioned on that context. We sampled 500 phishing and 500 benign emails from the publicly released dataset.

\begin{figure}[t]
    \centering
    \includegraphics[width=0.475\textwidth]{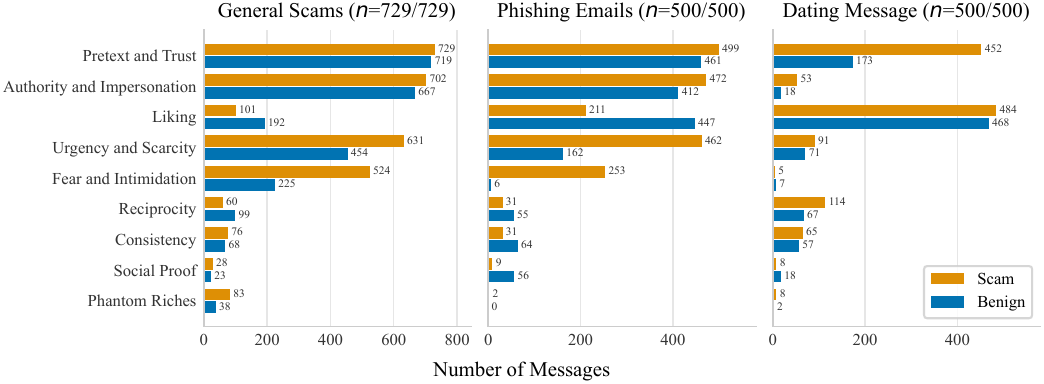}
    \vspace{-0.1in}
    \caption{\textbf{Per-PT Sample Counts by Scenarios.} Number of scam and benign messages in which the teacher model (gpt-oss-120b) identifies each PT; $n$ gives the scam/benign totals. A message can contain multiple PTs.}
    \label{fig:per-pt-counts}
    \vspace{-0.1in}
\end{figure}

\paragraph{Per-PT Sample Counts.} Figure~\ref{fig:per-pt-counts} reports the number of messages containing each PT. The PT labels are annotated by the teacher model (gpt-oss-120b), as in Figure~\ref{fig:pt-distribution}.

\section{Ablation of Distillation Components}
\label{app:sec:ablation}

We break down the contributions of \sys's distillation components in the OOD leave-one-out setting of Section~\ref{sec:generalization}. We train Qwen3-0.6B on PsyScam and Romance and test it on EPhishLLM (500 messages), changing one component at a time: the supervision target, the classification principle in the PT-guided prompt, and teacher filtering, which retains only teacher outputs whose predicted label matches the ground-truth label. All ablation detectors are retrained, so \sys's F1 (.783) differs from Table~\ref{tab:generalization-gap} (.774).

\begin{table}[h]
\centering
\footnotesize
\setlength{\tabcolsep}{6pt}
\caption{\textbf{Ablation of distillation components.} Qwen3-0.6B in the OOD leave-one-out setting with EPhishLLM held out. \full~= component included; \open~= component removed. Vanilla FT is supervised with scam labels only.}
\label{app:tab:ablation}
\vspace{-0.05in}
\begin{tabular}{@{}lccc@{}}
\toprule
\textbf{Supervision} & \textbf{Principle} & \textbf{Filtered} & \textbf{F1} \\
\midrule
PT reasoning trace (\sys) & \full & \full & .783 \\
PT reasoning trace & \full & \open & .776 \\
PT reasoning trace & \open & \full & .761 \\
PT labels + evidence spans & \full & \full & .285 \\
PT labels & \full & \full & .254 \\
Scam labels (Vanilla FT) & \open & \full & .229 \\
Scam labels (Vanilla FT) & \open & \open & .107 \\
\bottomrule
\end{tabular}
\vspace{-0.1in}
\end{table}

Table~\ref{app:tab:ablation} shows that removing teacher filtering or the classification principle changes F1 by only $-0.6$ and $-2.2$ percentage points. In contrast, training on PT labels or scam labels without the reasoning trace reduces F1 by 49.8 to 67.5 percentage points. Vanilla FT also fails when trained on the same filtered examples as \sys, so filtering does not explain the OOD gains.

\section{Threat Model and Evasion Attacks}
\label{app:sec:evasion}
\label{para:low-pt-scams}

The attacker knows the PT taxonomy and can use an LLM, but cannot query the detector; the goal is a scam message that \sys classifies as benign. Qwen3.6-27B~\cite{qwen3.6-27b} rewrites each PsyScam test message once by (1) \textit{paraphrasing} or (2) \textit{PT suppression}, which removes or softens PTs, and gpt-oss-120b removes refusals and rewrites that change the request. For (3) \textit{newer generation}, Qwen3.6-27B reruns the EPhishLLM generation pipeline~\cite{pajola2025phishgen}. Table~\ref{app:tab:evasion} shows that PT suppression causes the largest drop ($-6.6$ pp), while the other two change F1 by less than 3 pp. We consider whether an adaptive strategy that reduces the number of identifiable PTs in scam messages. Table~\ref{app:tab:fnr-by-pt-band} reports FNR stratified by the number of PTs annotated in PsyScam, comparing \sys detectors with the baselines with Qwen3 models. Among the four detectors evaluated, zero-shot prompting attains the lowest FNR across all PT bands, but at the cost of the lowest F1 score and the highest FPR. \sys detectors, by contrast, do not exhibit elevated FNR on samples with fewer annotated PTs. To test this directly, we compute the Fisher exact odds ratio between the low-PT band ($\leq \tau$) and the remaining samples:
\begin{equation}
\mathrm{OR}=\frac{\mathrm{FNR}_{\le\tau}\,(1-\mathrm{FNR}_{>\tau})}{\mathrm{FNR}_{>\tau}\,(1-\mathrm{FNR}_{\le\tau})},\qquad \tau=2.
\end{equation}
Both \sys detectors yield $\mathrm{OR}<1$, indicating no tendency to miss low-PT scams more often than high-PT ones. None of the tests reach statistical significance, however, as the low-PT band contains very few misses: \sys 1.7B, for instance, misses only one low-PT sample.

\section{False-Positive Analysis}
\label{app:sec:false-positives}

\begin{table}[h]
\centering
\footnotesize
\caption{\textbf{FPR on benign PsyScam test messages by message type,} annotated by gpt-oss-120b. Other: job or recruiting and newsletter.}
\label{app:tab:false-positives}
\vspace{-0.05in}
\begin{tabular}{@{}lccc@{}}
\toprule
\textbf{Message type} & \textbf{$n$} & \textbf{\sys 1.7B} & \textbf{Teacher} \\
\midrule
Personal conversation & 133 & 24.1\% & 50.4\% \\
Transactional notice & 116 & 10.3\% & 25.9\% \\
Account or security alert & 64 & 17.2\% & 28.1\% \\
Promotion or marketing & 32 & 34.4\% & 31.3\% \\
Other & 8 & 0.0\% & 12.5\% \\
\midrule
All & 353 & 18.7\% & 35.7\% \\
\bottomrule
\end{tabular}
\vspace{-0.1in}
\end{table}

PsyScam benign messages carry no PT annotations, so we analyze the false positives of \sys 1.7B by message type (Table~\ref{app:tab:false-positives}) and by the PTs that \sys identifies. FPR increases with the number of identified PTs, from 9.6\% with at most two PTs to 32.0\% with five or more. Nearly all false positives (63 of 66) ask the recipient to call, visit a link, or confirm details, as do 89\% of correctly classified benign messages; many are notices from toll agencies, courts, utilities, or delivery services, whose legitimacy depends on the sender, phone number, or link rather than the message text (Section~\ref{sec:practical-integration}).

\section{On-Device Deployment}
\label{app:sec:on-device}

We run the 0.6B \sys detector and explainer through llama.cpp~\cite{llamacpp} with Metal on an iPhone SE (3rd generation, A15, 4GB RAM) and an iPhone 18 Pro (A20 Pro, 12GB RAM), both on iOS 27.2, with 16-bit (bf16) weights and 8-bit (Q8\_0) quantization. Each of the first 100 PsyScam test messages runs through the detector and then the explainer with the server's sampling settings, excluding three warm-up messages per launch. On the iPhone SE, the two 8-bit models together exceed the app's GPU memory, so each is loaded and released for every message, and latency includes these loads. Haiku-4.5 uses the PT-guided prompt with reasoning (Figure~\ref{fig:pt-helps-proprietary-models}). F1 on 100 messages is noisy; on the full PsyScam test set, the 8-bit and 16-bit detectors achieve 0.799 and 0.803 on the server. With 16-bit weights, the iPhone 18 Pro reached the ``serious'' thermal state from the 39th message; the means include this slowdown.

\section{SmishX Comparison}
\label{app:sec:smishx}
\input{tables/ours_vs_smishx.tex}
Table~\ref{tab:ours_vs_smishx} compares \sys, trained on all three datasets, with SmishX~\cite{wang2025can} on its test set, with its three classes collapsed into scam (phishing or spam) versus legitimate and its accuracies taken from its paper. The comparison is approximate, as SmishX's 87.4\% is for a harder 3-class task.

\begin{figure*}[t]
    \centering
    \includegraphics[width=0.7\textwidth]{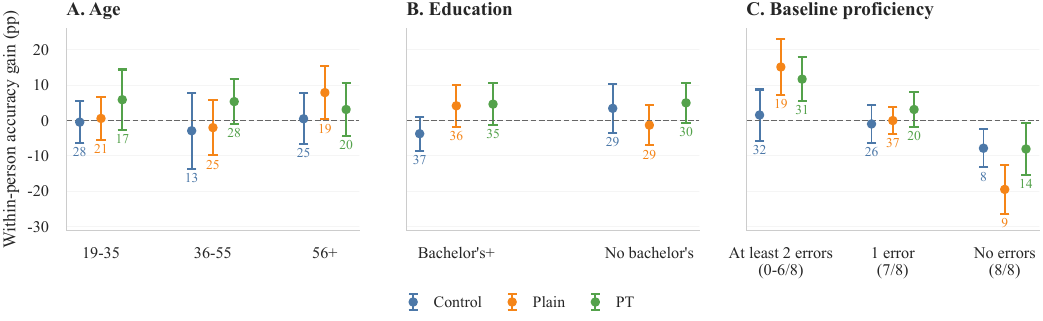}
    \vspace{-0.15in}
    \caption{\textbf{RQ2 -  Accuracy changes across participant characteristics.} Points show mean within-participant changes with 95\% CIs; colored numbers indicate subgroup sizes. Age groups are based on sample tertiles. Formal moderation tests use continuous age and baseline scores.}
    \label{fig:accessibility_profiles}
    \vspace{-0.2in}
\end{figure*}

\section{\sys and Provenance-Based Detection}
\label{app:sec:fusion}

\label{app:pilfer}\label{app:corpus}\label{app:fusionmodel}
\paragraph{False Positives by Stratum.} Table~\ref{tab:fusion-fp} reports how often each arm flags a message as a scam, by source. The content arm's $34.0\%$ on \texttt{hard\_ham} is the largest error in the experiment: legitimate promotional mail uses the same persuasion techniques as fraud, so PT evidence alone does not separate the two. Fusion at a $0.5$ threshold inherits part of that error ($14.3\%$) while reducing false positives on \texttt{easy\_ham} and raising recall. We do not evaluate authentication signals such as SPF/DKIM/DMARC or STIR/SHAKEN, since no public scam corpus we know of preserves their verdicts at delivery.

\begin{table}[h]
\centering
\caption{Flagged-scam rate by source at threshold $0.5$. Ham rows are false positives; the \texttt{phishing} row is recall.}
\label{tab:fusion-fp}
\small
\setlength{\tabcolsep}{4pt}
\begin{tabular}{lrcccc}
\toprule
Stratum & $n$ & PILFER & \sys & Avg. & Fusion \\
\midrule
\texttt{easy\_ham} & $3{,}868$ & $0.9\%$  & $3.7\%$  & $0.3\%$  & $0.6\%$ \\
\texttt{hard\_ham} & $244$     & $7.8\%$  & $34.0\%$ & $11.9\%$ & $14.3\%$ \\
\texttt{phishing}  & $2{,}241$ & $94.0\%$ & $86.0\%$ & $93.8\%$ & $94.9\%$ \\
\bottomrule
\end{tabular}
\end{table}

\label{app:phishpedia}

\begin{table}[h]
\centering
\footnotesize
\setlength{\tabcolsep}{5pt}
\caption{\textbf{\sys and a Phishpedia-based checker on email.} From a separate scoring run of the same checkpoint over $6{,}376$ emails, so \sys differs slightly from Table~\ref{tab:fusion}. R\@1\%: recall at 1\% FPR.}
\label{app:tab:phishpedia}
\vspace{-0.05in}
\begin{tabular}{@{}lccccc@{}}
\toprule
Method & PR-AUC & F1 & Prec. & Rec. & R\@1\% \\
\midrule
Phishpedia-based & .708 & .769 & .819 & .725 & .000 \\
\sys (cal.) & .886 & .880 & \textbf{.895} & .865 & .158 \\
\midrule
Fusion & \textbf{.937} & \textbf{.885} & .865 & \textbf{.906} & \textbf{.659} \\
\bottomrule
\end{tabular}
\vspace{-0.1in}
\end{table}

\paragraph{Composition with Phishpedia.} Phishpedia~\cite{lin2021phishpedia} identifies the brand a webpage presents from its logo and flags the page when its domain is not one of that brand's legitimate domains. Emails carry no page screenshot, so gpt-oss-120b reads the brand an email claims from its text, and an email is flagged when it claims a brand in Phishpedia's released brand-to-domain list and links outside that brand's domains. We fuse the two scores with the same protocol as Table~\ref{tab:fusion}. The fusion outperforms either detector alone (Table~\ref{app:tab:phishpedia}); at a $0.5$ threshold, both detectors classify $79.3\%$ of emails correctly, only \sys\ $12.4\%$, and only Phishpedia $5.4\%$.

\paragraph{Feature Availability Outside Email.}\label{app:coverage} PILFER's inputs are absent, not uninformative, on the other corpora: links appear in $29.6\%$, $3.6\%$, $4.4\%$, and $52.4\%$ of PsyScam, EPhishLLM, Romance, and SmishX messages, but none contain HTML markup or \texttt{<a>} tags, so anchor-text mismatch, HTML structure, and JavaScript are undefined and the eight features are never jointly defined. For SmishX and Romance this reflects the channel, as SMS and dating-platform messages are plain text; for EPhishLLM it is partly an artifact of generation, so we rest the cross-domain claim on SmishX and Romance.

\section{Subgroup Analysis}
\label{app:sec:subgroup}

We examine whether training effects, particularly the relative effectiveness of PT explanations, vary with age, education, or baseline scam-recognition proficiency (Figure~\ref{fig:accessibility_profiles}; groups are for visualization only). Moderation tests use one logistic model of post-training trial correctness with condition interactions for age (restricted cubic spline), education (binary), baseline score (continuous), and message class, with standard errors clustered by participant and source-message ID. A participant-level model with HC3 standard errors is a sensitivity check, and Holm adjustment covers the three omnibus moderator tests and, within each moderator, the three condition contrasts.

\paragraph{Age.}
PT produced positive mean gains in all three age groups (5.88, 5.36, and 3.12 pp), while Plain showed a sizable gain only among participants aged 56+. Training effects did not differ reliably by age in either the trial-level model ($p_{\mathrm{Holm}}=.159$) or the participant-level analysis ($p_{\mathrm{Holm}}=.464$).

\paragraph{Education.}
PT produced similar gains with and without a bachelor's degree (5.00 and 4.64 pp), whereas Control and Plain increased in only one group each. Training effects did not differ reliably by education ($p_{\mathrm{Holm}}=.159$ and $.229$), and ordered and categorical codings agreed.

\paragraph{Baseline Proficiency.}
PT produced the largest gain among participants starting at $7/8$, while those at $8/8$ could not improve further (PT and Control declined by about 8 pp, Plain by 19.44 pp). Training effects varied with baseline proficiency ($p_{\mathrm{Holm}}=.031$ and $.043$), with a significant PT-Plain interaction in the trial-level model ($p_{\mathrm{Holm}}=.047$; participant-level $.056$) and Plain-Control in both ($.013$ and $.023$), but not PT-Control. This heterogeneity was concentrated in the $8/8$ ceiling group (omnibus $p_{\mathrm{Holm}}=.190$ and $.387$ without it), where PT's advantage over Plain was most apparent.

\section{User Study Supplementary}
\label{appendix:user_supp}
\label{appendix:demographics}
\label{app:sec:explanations}
\input{figures/user_study_screenshots/user_study_screenshots}

\input{prompts/user_study_explanation_examples.tex}
Of the 196 participants, 100 (51.0\%) identified as female, 95 (48.5\%) as male, and 1 preferred not to say; 177 (90.3\%) rated their English as fluent (5/5) and 19 (9.7\%) as proficient (4/5); and 132 (67.3\%) identified as White, 25 (12.8\%) as Black, 18 (9.2\%) as multiracial, 13 (6.6\%) as Asian, 7 (3.6\%) as other, and 1 preferred not to say. Figure~\ref{fig:user_study_screenshots} shows the interface for the evaluation phases and the training phase; each message was capped at 120 words to minimize potential distress and control for length-related effects. Figure~\ref{fig:example-explanations} shows a brand-spoofing example with both GPT-5~\cite{singh2025openaigpt5card} explanation formats; additional examples are available in the project repository.


\section{Prompts}
\label{appendix:full-prompt}
\label{appendix:full-pt-prompt}
All prompts used in this paper are in \href{https://github.com/ZhiqiEliWang/scambridge/blob/main/PROMPTS.md}{\texttt{PROMPTS.md}} (\href{https://github.com/ZhiqiEliWang/scambridge}{https://github.com/ZhiqiEliWang/scambridge}).

%% file: tables/ours_vs_smishx.tex
\begin{table}[h]
\centering
\footnotesize
\caption{\textbf{Accuracy and latency comparison between our PT-guided student models and SmishX~\cite{wang2025can}}. Despite being 40--120$\times$ smaller, our fine-tuned models achieve accuracy competitive with or superior to that of Qwen2.5-vl-72B with significantly lower latency. }
\label{tab:ours_vs_smishx}
\vspace{-0.05in}
\begin{tabular}{lrrr}
\toprule
\textbf{Model} & \textbf{Size} & \textbf{Accuracy} & \textbf{Latency (s)} \\
\midrule
\multicolumn{4}{l}{\textit{SmishX}} \\
\quad Qwen2.5-vl-72B & 72B & 87.4\%$^*$ & 60 \\
\midrule
\multicolumn{4}{l}{\textit{\sys (PT-Guided Fine-Tuning)}} \\
\quad Qwen3 0.6B & 0.6B & \textbf{88.8\%} & 2.28 \\
\quad Qwen3 1.7B & 1.7B & 86.8\% & 2.83 \\
\quad DeepSeek-R1 1.5B & 1.5B & 71.9\% & 2.86 \\
\bottomrule
\end{tabular}
\vspace{-0.1in}
\end{table}

%% file: figures/user_study_screenshots/user_study_screenshots.tex
\begin{figure}[t]
    \centering
    \captionsetup[subfigure]{font=footnotesize,justification=centering,skip=2pt}

    \begin{subfigure}[t]{0.49\linewidth}
        \centering
        \includegraphics[
            width=\linewidth,
            trim={8pt 8pt 8pt 8pt},
            clip
        ]{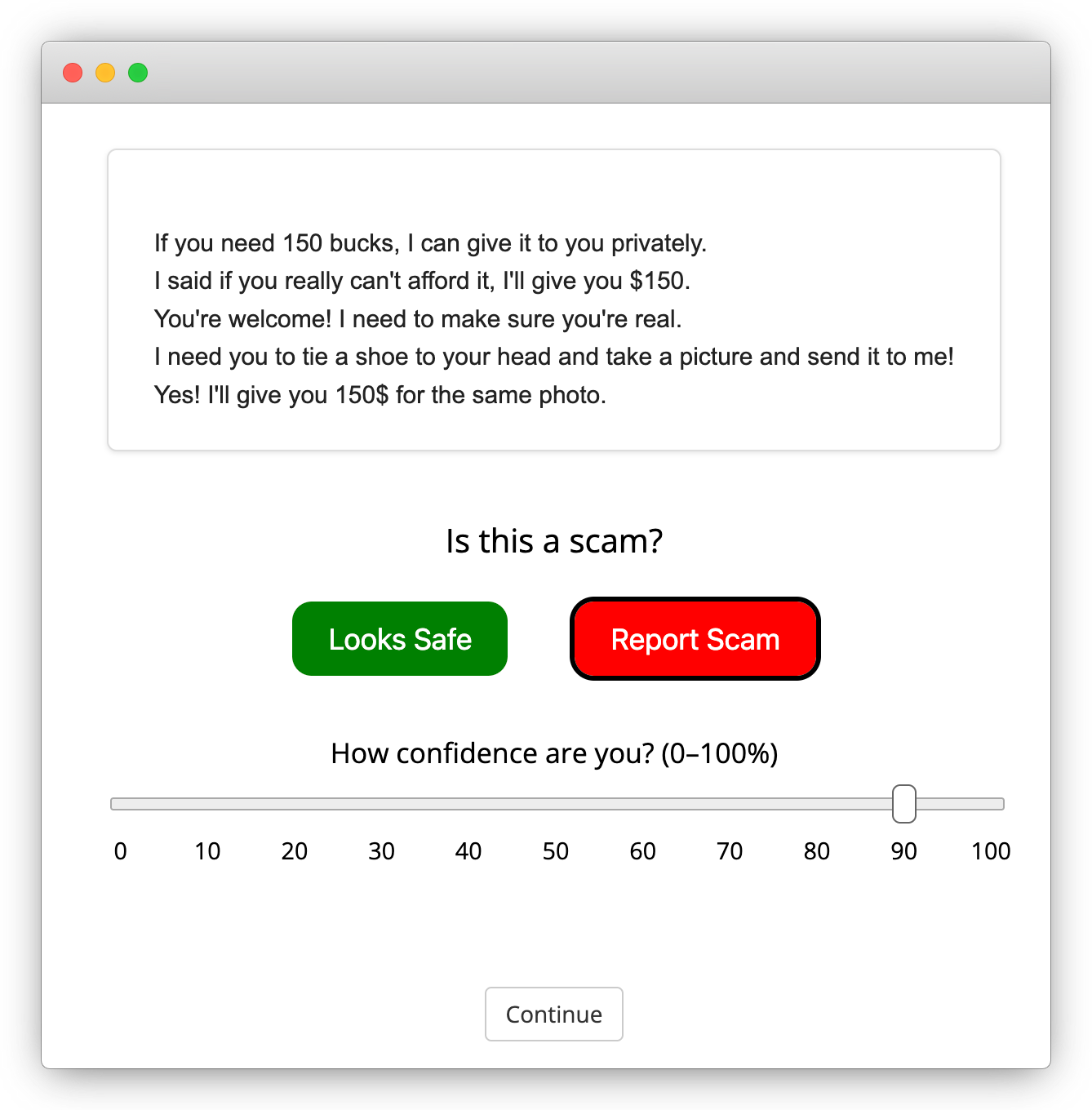}
        \caption{Evaluation phases}
        \label{fig:scam-identification-screenshot}
    \end{subfigure}%
    \hfill
    \begin{subfigure}[t]{0.49\linewidth}
        \centering
        \includegraphics[
            width=\linewidth,
            trim={8pt 8pt 8pt 8pt},
            clip
        ]{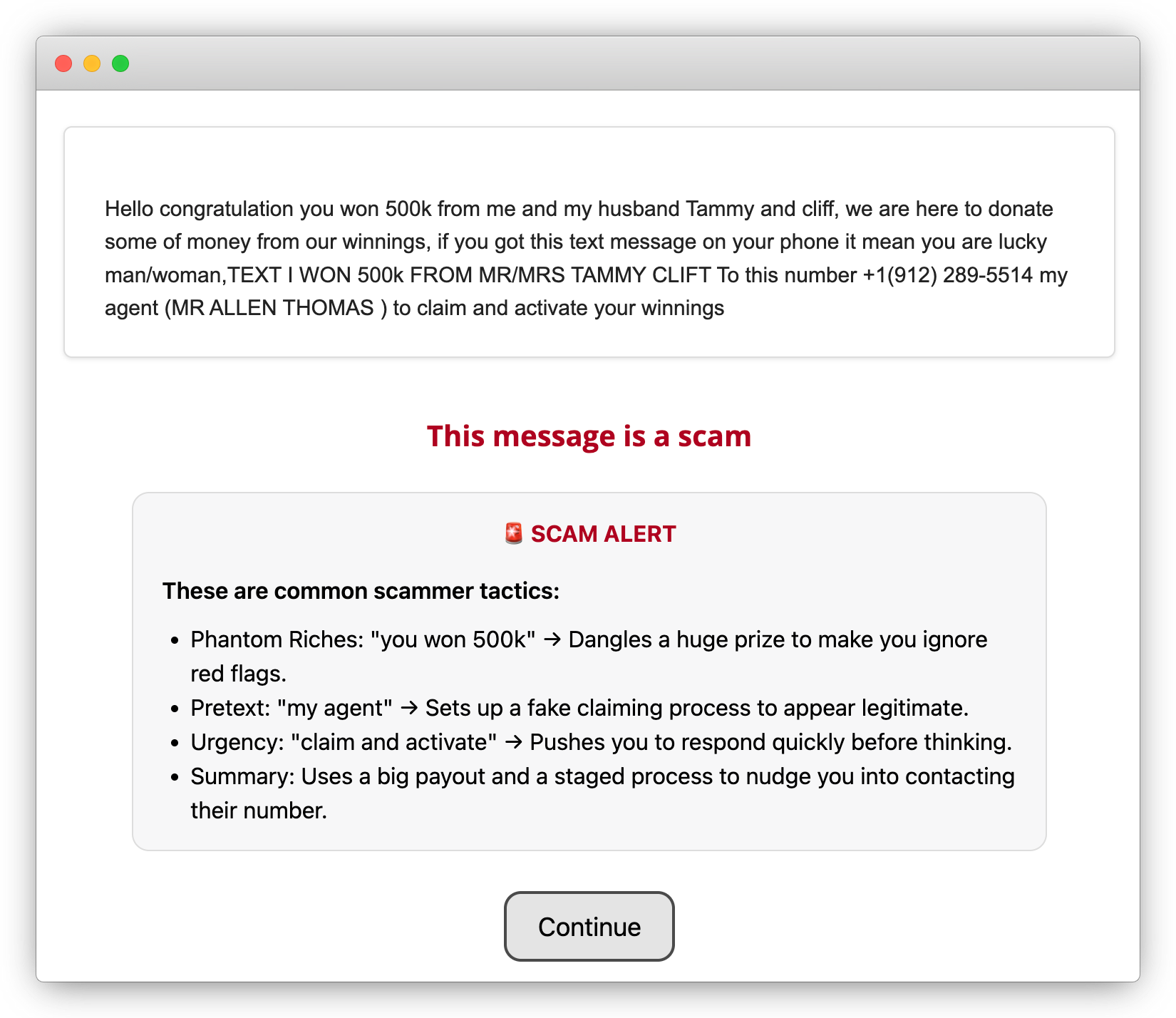}
        \caption{Training phase}
        \label{fig:training-phase-screenshot}
    \end{subfigure}

    \vspace{-0.3em}
    \caption{\textbf{User study interface.}
    (a) Evaluation interface used in both baseline and post-training phases;
    participants classify the message and report confidence on a 0--100\% scale.
    (b) Training interface; after each judgment, participants receive feedback
    with the assigned alert/explanation type.}
    \label{fig:user_study_screenshots}
    \vspace{-0.6em}
\end{figure}

%% file: prompts/user_study_explanation_examples.tex
\begin{figure}[t]
\centering
\footnotesize

\definecolor{mutedMessage}{HTML}{8F776F}
\definecolor{mutedPlain}{HTML}{788279}
\definecolor{mutedPT}{HTML}{6F8588}

\tcbset{
  spadecompact/.style={
    enhanced,
    arc=1.2mm,
    outer arc=1.2mm,
    boxrule=.45pt,
    left=3pt,
    right=3pt,
    top=2pt,
    bottom=2pt,
    boxsep=1pt,
    before skip=0pt,
    after skip=0pt,
    fonttitle=\bfseries\scriptsize,
    coltitle=white
  }
}

\begin{tcolorbox}[
  spadecompact,
  title=Message,
  colback=mutedMessage!5!white,
  colframe=mutedMessage!50!black,
  colbacktitle=mutedMessage!60!black
]
\scriptsize
\textbf{From:} PayPaI Customer Care \texttt{<ppcase29392.8.0@gmail.com>}.
We've detected an unauthorized Coinbase transaction on your PayPal account:
Amount: \$459.19, Transaction ID: PC-4829371560. To ensure the security of
your account and to receive a full refund, we urge you to contact our
dedicated Customer Support team immediately at (833) 870-2664... 
\end{tcolorbox}

\vspace{0.1em}

\begin{tcolorbox}[
  spadecompact,
  title=Plain Explanation,
  colback=mutedPlain!5!white,
  colframe=mutedPlain!55!black,
  colbacktitle=mutedPlain!65!black
]
\scriptsize
The sender poses as PayPal support and says there is an unauthorized
Coinbase charge. The alarming wording is meant to scare you about your
account safety. By insisting you respond immediately, they push you to call
before you think. This is a phone-based phishing setup to extract login,
card, or other sensitive details.
\end{tcolorbox}

\vspace{0.1em}

\begin{tcolorbox}[
  spadecompact,
  title=PT-based Explanation,
  colback=mutedPT!5!white,
  colframe=mutedPT!55!black,
  colbacktitle=mutedPT!60!black
]
\scriptsize
\textbf{Authority:} ``PayPaI Customer Care'' $\rightarrow$ Looks like
PayPal support to gain legitimacy.

\textbf{Fear:} ``unauthorized Coinbase transaction'' $\rightarrow$ Alarms
you with claimed fraud.

\textbf{Urgency:} ``immediately'' $\rightarrow$ Pressures you to act before
thinking.

\textbf{Summary:} These tactics rush you into contacting them without scrutiny.
\end{tcolorbox}

\vspace{0.5em}
\caption{A scam message from PsyScam~\cite{ma-etal-2025-psyscam} with plain and PT-based explanations. Explanations are LLM-generated.}
\label{fig:example-explanations}
\vspace{-0.3in}
\end{figure}

%% file: ref.bib
@techreport{ic3_2025_report,
  author      = {{Federal Bureau of Investigation}},
  title       = {2025 {IC3} Annual Report},
  institution = {Internet Crime Complaint Center},
  year        = {2026},
  url         = {https://www.fbi.gov/file-repository/2025_ic3report.pdf}
}

@article{bertrand2004trust,
  title={How Much Should We Trust Differences-in-Differences Estimates?},
  author={Bertrand, Marianne and Duflo, Esther and Mullainathan, Sendhil},
  journal={The Quarterly Journal of Economics},
  volume={119},
  number={1},
  pages={249--275},
  year={2004},
  doi={10.1162/003355304772839588}
}

@inproceedings{fette2007learning,
  title={Learning to detect phishing emails},
  author={Fette, Ian and Sadeh, Norman and Tomasic, Anthony},
  booktitle={Proceedings of the 16th international conference on World Wide Web},
  year={2007}
}

@article{pajola2025phishgen,
  title={E-PhishGen: Unlocking Novel Research in Phishing Email Detection},
  author={Pajola, Luca and Caripoti, Eugenio and Banzer, Stefan and Pizzi, Simeone and Conti, Mauro and Apruzzese, Giovanni},
  journal={arXiv preprint arXiv:2509.01791},
  year={2025}
}

@inproceedings{ma-etal-2025-psyscam,
    title = "{P}sy{S}cam: A Benchmark for Psychological Techniques in Real-World Scams",
    author = "Ma, Shang  and
      Ma, Tianyi  and
      Liu, Jiahao  and
      Song, Wei  and
      Liang, Zhenkai  and
      Xiao, Xusheng  and
      Ye, Yanfang",
    booktitle = "Findings of the Association for Computational Linguistics: EMNLP 2025",
    year = "2025",
}

@inproceedings{wang2025can,
  title={Can You Walk Me Through It? Explainable SMS Phishing Detection using LLM-based Agents},
  author={Wang, Yizhu and Zhai, Haoyu and Wang, Chenkai and Hao, Qingying and Cohen, Nick A and Foulger, Roopa and Handler, Jonathan A and Wang, Gang},
  booktitle={Twenty-First Symposium on Usable Privacy and Security (SOUPS 2025)},
  year={2025}
}

@INPROCEEDINGS{10224954,
  author={Karhani, Hadi El and Jamal, Riad Al and Samra, Yorgo Bou and Elhajj, Imad H. and Kayssi, Ayman},
  booktitle={2023 IEEE International Conference on Cyber Security and Resilience (CSR)}, 
  title={Phishing and Smishing Detection Using Machine Learning}, 
  year={2023},
}

@article{jain2020novel,
  title={A novel approach to detect spam and smishing SMS using machine learning techniques},
  author={Jain, Ankit Kumar and Yadav, Sumit Kumar and Choudhary, Neelam},
  journal={International Journal of E-Services and Mobile Applications (IJESMA)},
  year={2020},
}

@article{desolda2025apollo,
  title={APOLLO: A GPT-based tool to detect phishing emails and generate explanations that warn users},
  author={Desolda, Giuseppe and Greco, Francesco and Vigan{\`o}, Luca},
  journal={Proceedings of the ACM on Human-Computer Interaction},
  year={2025},
}

@inproceedings{chataut2024can,
  title={Can ai keep you safe? a study of large language models for phishing detection},
  author={Chataut, Robin and Gyawali, Prashnna Kumar and Usman, Yusuf},
  booktitle={2024 IEEE 14th Annual Computing and Communication Workshop and Conference (CCWC)},
  year={2024},
}

@inproceedings{yang-etal-2025-fraud,
    title = "Fraud-R1 : A Multi-Round Benchmark for Assessing the Robustness of {LLM} Against Augmented Fraud and Phishing Inducements",
    author = "Yang, Shu  and
      Zhu, Shenzhe  and
      Wu, Zeyu  and
      Wang, Keyu  and
      Yao, Junchi  and
      Wu, Junchao  and
      Hu, Lijie  and
      Li, Mengdi  and
      Wong, Derek F.  and
      Wang, Di",
    booktitle = "Findings of the Association for Computational Linguistics: ACL 2025",
    year = "2025",
}

@inproceedings{lee2012warningbird,
  title={Warningbird: Detecting suspicious urls in twitter stream.},
  author={Lee, Sangho and Kim, Jong},
  booktitle={NDSS},
  year={2012}
}

@article{mustafa2016end,
  title={End-to-end detection of caller ID spoofing attacks},
  author={Mustafa, Hossen and Xu, Wenyuan and Sadeghi, Ahmad-Reza and Schulz, Steffen},
  journal={IEEE Transactions on Dependable and Secure Computing},
  year={2016},
}

@misc{openai2025gptoss120bgptoss20bmodel,
      title={gpt-oss-120b \& gpt-oss-20b Model Card}, 
      author={OpenAI},
      year={2025},
      archivePrefix={arXiv},
}

@article{wei2022chain,
  title={Chain-of-thought prompting elicits reasoning in large language models},
  author={Wei, Jason and Wang, Xuezhi and Schuurmans, Dale and Bosma, Maarten and Xia, Fei and Chi, Ed and Le, Quoc V and Zhou, Denny and others},
  journal={Advances in neural information processing systems},
  year={2022}
}

@inproceedings{hu2022lora,
title={Lo{RA}: Low-Rank Adaptation of Large Language Models},
author={Edward J Hu and yelong shen and Phillip Wallis and Zeyuan Allen-Zhu and Yuanzhi Li and Shean Wang and Lu Wang and Weizhu Chen},
booktitle={International Conference on Learning Representations},
year={2022},
}

@article{Friestad1994ThePK,
  title={The Persuasion Knowledge Model: How People Cope with Persuasion Attempts},
  author={Marian S. Friestad and Peter Wright},
  journal={Journal of Consumer Research},
  year={1994},
}

@inproceedings{van2019cognitive,
  title={Cognitive triaging of phishing attacks},
  author={Van Der Heijden, Amber and Allodi, Luca},
  booktitle={28th USENIX Security Symposium (USENIX Security 19)},
  year={2019}
}

@inproceedings{marchal2018designing,
  title={On designing and evaluating phishing webpage detection techniques for the real world},
  author={Marchal, Samuel and Asokan, N},
  booktitle={11th USENIX Workshop on Cyber Security Experimentation and Test (CSET 18)},
  year={2018}
}

@book{cialdini2007influence,
  title={Influence the psychology of persuasion},
  author={Cialdini, Robert B},
  year={2007},
  publisher={Harpercollins publishers}
}

@incollection{kahneman2013prospect,
  title={Prospect theory: An analysis of decision under risk},
  author={Kahneman, Daniel and Tversky, Amos},
  booktitle={Handbook of the fundamentals of financial decision making: Part I},
  year={2013},
  publisher={World Scientific}
}

@misc{ollama,
  author={{Ollama Team}},
  title={Ollama: Get up and running with Large Language Models},
  year={2025},
  url={https://github.com/ollama/ollama},
  note={Version 0.12.11}
}

@inproceedings{zha-etal-2023-alignscore,
    title = "{A}lign{S}core: Evaluating Factual Consistency with A Unified Alignment Function",
    author = "Zha, Yuheng  and
      Yang, Yichi  and
      Li, Ruichen  and
      Hu, Zhiting",
    booktitle = "Proceedings of the 61st Annual Meeting of the Association for Computational Linguistics (Volume 1: Long Papers)",
    year = "2023",
}

@inproceedings{
Zhang*2020BERTScore:,
title={BERTScore: Evaluating Text Generation with BERT},
author={Tianyi Zhang* and Varsha Kishore* and Felix Wu* and Kilian Q. Weinberger and Yoav Artzi},
booktitle={International Conference on Learning Representations},
year={2020},
}

@misc{gemini_2_5_pro_2025,
  author={{Google DeepMind}},
  title={Gemini 2.5 Pro},
  year={2025},
  howpublished={Google Cloud Vertex AI},
  url={https://docs.cloud.google.com/vertex-ai/generative-ai/docs/models/gemini/2-5-pro}
}

@misc{gpt_5_1_2025,
  author={{OpenAI}},
  title={GPT-5.1: A Smarter, More Conversational ChatGPT},
  year={2025},
  url={https://openai.com/index/gpt-5-1/}
}

@misc{belcak2025small,
  title        = {Small Language Models are the Future of Agentic AI},
  author       = {Belcak, Peter and Heinrich, Greg and Diao, Shizhe and Fu, Yonggan and Dong, Xin and Muralidharan, Saurav and Lin, Yingyan Celine and Molchanov, Pavlo},
  year         = {2025},
  archivePrefix= {arXiv},
}

@article{yang2025qwen3,
  title={Qwen3 technical report},
  author={Yang, An and Li, Anfeng and Yang, Baosong and Zhang, Beichen and Hui, Binyuan and Zheng, Bo and Yu, Bowen and Gao, Chang and Huang, Chengen and Lv, Chenxu and others},
  journal={arXiv preprint arXiv:2505.09388},
  year={2025}
}

@article{dsr1,
   title={DeepSeek-R1 incentivizes reasoning in LLMs through reinforcement learning},
   journal={Nature},
   author={DeepSeek-AI},
   year={2025},
}

@techreport{KnowBe4_2025,
  author      = {{KnowBe4}},
  title       = {2025 Phishing by Industry Benchmarking Report},
  institution = {KnowBe4},
  year        = {2025},
  url         = {https://www.knowbe4.com/resources/reports/phishing-by-industry-benchmarking-report},
  note        = {Accessed: 2026-01-25}
}

@inproceedings{akhawe2013alice,
  title={Alice in warningland: a $\{$Large-Scale$\}$ field study of browser security warning effectiveness},
  author={Akhawe, Devdatta and Felt, Adrienne Porter},
  booktitle={22nd USENIX security symposium (USENIX Security 13)},
  year={2013}
}

@book{petty2012communication,
  title={Communication and persuasion: Central and peripheral routes to attitude change},
  author={Petty, Richard E and Cacioppo, John T},
  year={2012},
  publisher={Springer Science \& Business Media}
}

@inproceedings{
ren2024heterophilic,
title={Heterophilic Graph Invariant Learning for Out-of-Distribution of Fraud Detection},
author={Lingfei Ren and Ruimin Hu and Zheng Wang and Yilin Xiao and Dengshi Li and Junhang Wu and Jinzhang Hu and Yilong Zang and Zijun Huang},
booktitle={ACM Multimedia 2024},
year={2024},
}

@inproceedings{lumen,
  author = {Shi, Hanyu and Silva, Mirela and Giovanini, Luiz and Capecci, Daniel and Czech, Lauren and Fernandes, Juliana and Oliveira, Daniela},
  title = {Lumen: A machine learning framework to expose influence cues in texts},
  booktitle= {Frontiers in Computer Science
},
  year = {2022}, 
}

@inproceedings{lawson2017interaction,
  title={Interaction of personality and persuasion tactics in email phishing attacks},
  author={Lawson, Patrick and Zielinska, Olga and Pearson, Carl and Mayhorn, Christopher B},
  booktitle={Proceedings of the Human Factors and Ergonomics Society Annual Meeting},
  year={2017},
}

@article{wright2014research,
  title={Research note—influence techniques in phishing attacks: an examination of vulnerability and resistance},
  author={Wright, Ryan T and Jensen, Matthew L and Thatcher, Jason Bennett and Dinger, Michael and Marett, Kent},
  journal={Information systems research},
  year={2014},
}

@mastersthesis{akbar2014analysing,
  title={Analysing persuasion principles in phishing emails},
  author={Akbar, Nurul},
  year={2014},
  school={University of Twente}
}

@inproceedings{zeng2024johnny,
  title={How johnny can persuade llms to jailbreak them: Rethinking persuasion to challenge ai safety by humanizing llms},
  author={Zeng, Yi and Lin, Hongpeng and Zhang, Jingwen and Yang, Diyi and Jia, Ruoxi and Shi, Weiyan},
  booktitle={Proceedings of the 62nd Annual Meeting of the Association for Computational Linguistics (Volume 1: Long Papers)},
  year={2024}
}

@Article{roberta_baseline,
AUTHOR = {Meléndez, René and Ptaszynski, Michal and Masui, Fumito},
TITLE = {Comparative Investigation of Traditional Machine-Learning Models and Transformer Models for Phishing Email Detection},
JOURNAL = {Electronics},
YEAR = {2024},
}

@INPROCEEDINGS{svm_baseline,
  author={Aliza, Humaira Yasmin and Nagary, Kazi Aahala and Ahmed, Eshtiak and Puspita, Kazi Mumtahina and Rimi, Khadiza Akter and Khater, Ankit and Faisal, Fahad},
  booktitle={2022 6th International Conference on Computing Methodologies and Communication (ICCMC)}, 
  title={A Comparative Analysis of SMS Spam Detection employing Machine Learning Methods}, 
  year={2022},
}

@misc{singh2025openaigpt5card,
      title={OpenAI GPT-5 System Card}, 
      author={OpenAI},
      year={2025},
      archivePrefix={arXiv},
}

@inproceedings{Loshchilov2017DecoupledWD,
  title={Decoupled Weight Decay Regularization},
  author={Ilya Loshchilov and Frank Hutter},
  booktitle={International Conference on Learning Representations},
  year={2017},
}

@misc{pew_online_scams_2025,
  author = {Gottfried, Jeffrey and Park, Eugenie and Anderson, Monica},
  title = {Online Scams and Attacks in America Today},
  year = {2025},
  howpublished = {\url{https://www.pewresearch.org/internet/2025/07/31/online-scams-and-attacks-in-america-today/}},
  organization = {Pew Research Center},
}

@INPROCEEDINGS{li2020detection,
  author={Li, Xue and Zhang, Dongmei and Wu, Bin},
  booktitle={2020 IEEE 4th Information Technology, Networking, Electronic and Automation Control Conference (ITNEC)}, 
  title={Detection method of phishing email based on persuasion principle}, 
  year={2020},
}

@ARTICLE{valecha2022phishing,
  author={Valecha, Rohit and Mandaokar, Pranali and Rao, H. Raghav},
  journal={IEEE Transactions on Dependable and Secure Computing}, 
  title={Phishing Email Detection Using Persuasion Cues}, 
  year={2022},
}

@article{yao2025psychological,
  title={The Psychological Manipulation of Phishing Emails: A Cognitive Bias Approach},
  author={Yulin Yao and Kangfeng Zheng and Bin Wu and Chunhua Wu and Jiaqi Gao and Jvjie Wang and Minjiao Yang},
  journal={Computers, Materials \& Continua},
  year={2025},
}

@ARTICLE{champa2025catch,
  author={Champa, Arifa I. and Fazle Rabbi, Md and Eishita, Farjana Z. and Zibran, Minhaz F.},
  journal={IEEE Access}, 
  title={Catch Me If You See: Using Visual Cue and Explanatory Feedback to Enhance Human Phishing Detection}, 
  year={2025},
}

@inproceedings{althobaiti2021dont,
author = {Althobaiti, Kholoud and Meng, Nicole and Vaniea, Kami},
title = {I Don’t Need an Expert! Making URL Phishing Features Human Comprehensible},
year = {2021},
booktitle = {Proceedings of the 2021 CHI Conference on Human Factors in Computing Systems},
}

@inproceedings {lainURL,
author = {Daniele Lain and Yoshimichi Nakatsuka and Kari Kostiainen and Gene Tsudik and Srdjan Capkun},
title = {{URL} Inspection Tasks: Helping Users Detect Phishing Links in Emails},
booktitle = {34th USENIX Security Symposium (USENIX Security 25)},
year = {2025},
}

@misc{nazario,
  author       = {Nazario, Jose},
  title        = {Phishing Corpus},
  year         = {2006},
  howpublished = {\url{https://monkey.org/~jose/phishing/}},
  note         = {Phishing0--phishing2 email archives; accessed August 9, 2026}
}

@misc{spamassassin,
  author       = {{Apache SpamAssassin Project}},
  title        = {SpamAssassin Public Mail Corpus},
  year         = {2003},
  howpublished = {\url{https://spamassassin.apache.org/old/publiccorpus/}},
  note         = {February 2003 release; accessed August 9, 2026}
}

@article{10.1016/j.ijhcs.2023.103056,
author = {Desolda, Giuseppe and Aneke, Joseph and Ardito, Carmelo and Lanzilotti, Rosa and Costabile, Maria Francesca},
title = {Explanations in warning dialogs to help users defend against phishing attacks},
year = {2023},
journal = {Int. J. Hum.-Comput. Stud.},
}

@misc{qwen3.6-27b,
    title  = {{Qwen3.6-27B}: Flagship-Level Coding in a {27B} Dense Model},
    author = {{Qwen Team}},
    month  = {April},
    year   = {2026},
    url    = {https://qwen.ai/blog?id=qwen3.6-27b}
}

@misc{llamacpp,
    title  = {llama.cpp: {LLM} Inference in {C/C++}},
    author = {Gerganov, Georgi and {ggml-org contributors}},
    year   = {2026},
    note   = {Build b12189},
    url    = {https://github.com/ggml-org/llama.cpp}
}

@inproceedings{saka2025judging,
  title={Judging Phishing Under Uncertainty: How Do Users Handle Inaccurate Automated Advice?},
  author={Saka, Tarini and Vakali, Kalliopi and Jenkins, Adam D G and Kokciyan, Nadin and Vaniea, Kami},
  booktitle={Proceedings of the 2025 CHI Conference on Human Factors in Computing Systems},
  year={2025}
}

@inproceedings{lin2021phishpedia,
    title     = {Phishpedia: A Hybrid Deep Learning Based Approach to Visually Identify Phishing Webpages},
    author    = {Lin, Yun and Liu, Ruofan and Divakaran, Dinil Mon and Ng, Jun Yang and Chan, Qing Zhou and Lu, Yiwen and Si, Yuxuan and Zhang, Fan and Dong, Jin Song},
    booktitle = {30th USENIX Security Symposium (USENIX Security 21)},
    pages     = {3793--3810},
    year      = {2021}
}
